\documentclass[preprint,12pt]{elsarticle}

\usepackage{amssymb}
\usepackage{amsmath}
\usepackage{bm}

\usepackage{multirow}
\usepackage[colorlinks=true,linkcolor=blue,citecolor=blue,urlcolor=blue]{hyperref}

\graphicspath{{./}}
\def\degree{\ensuremath{^\circ}}

\journal{Energy}

\begin{document}

\begin{frontmatter}



\title{Motion-induced mitigation of rotor-level fluctuations in floating dual-rotor tidal turbines under wave--current conditions} 


\author[thu]{Han Li} 
\author[thu]{Jing Yuan}

\affiliation[thu]{organization={Department of Hydraulic Engineering, Tsinghua University},
            city={Beijing},
            postcode={100084},
            country={China}}

\begin{abstract}
Floating platforms have emerged as a promising alternative to conventional seabed-mounted horizontal-axis tidal turbines, offering reduced installation costs and access to faster near-surface currents. However, the hydrodynamic performance of floating tidal turbines remains poorly understood, as many existing studies rely on prescribed platform motions or simplified platform geometries that do not resolve fully coupled fluid--structure--mooring interactions. In this study, a computational fluid dynamics model is developed within the OpenFOAM framework to investigate the hydrodynamic behavior of a dual-rotor floating tidal energy platform constrained by a catenary mooring system. Specifically, the Actuator Line Method is embedded within a moving overset mesh to dynamically couple turbine blade forces with the resolved platform geometry and six-degree-of-freedom motion. The results indicate that platform motion is governed primarily by wave excitation, whereas turbine loading mainly provides pitch damping. Furthermore, platform motion mitigates rotor-level power and thrust coefficient fluctuations under combined wave--current conditions, although single-blade hydrodynamic contributions to power and thrust remain comparable to those in fixed cases. Spectral analysis links this mitigation to a weakened wave-frequency component and enhanced sideband components, the latter of which cancel when summed over the three blades because of inter-blade phase offsets. These findings reveal complex motion--load feedback mechanisms in floating tidal turbine platforms and underscore the value of fully coupled numerical modeling for predicting hydrodynamic performance and unsteady blade loading.
\end{abstract}


\begin{highlights}
\item An actuator line model tracks rotors on a moving overset grid.
\item Turbine loads damp pitch motion but do slight positive surge work in short waves.
\item Platform motion mitigates rotor-level fluctuations in turbine performance.
\item Blade-level hydrodynamic fluctuations remain comparable for fixed and floating cases.
\item Motion-induced spectral redistribution and phase cancellation are elucidated.
\end{highlights}


\end{frontmatter}



\section{Introduction} \label{sec1}

The urgent demand to reduce carbon emissions and mitigate climate change has accelerated the deployment of renewable energy technologies. Among these, tidal current energy has emerged as a particularly promising marine resource, characterized by its high predictability and substantial power density \cite{RN28}. Various devices have been developed to harness tidal currents, with horizontal-axis tidal turbines (HATTs) emerging as the dominant technology due to their high efficiency and technological maturity inherited from the wind energy industry \cite{RN9}. While early developments primarily focused on bottom-fixed structures, recent trends have shifted toward floating horizontal-axis tidal turbines (FHATTs) and multi-rotor systems \cite{RN3}. These floating configurations offer access to faster currents near the free surface and reduce installation and maintenance costs, especially in deep-water sites. A notable example of this technological progression is the Orbital Marine Power O2 \cite{RN15} and its successor, the O2-X, both of which employ a dual-rotor arrangement.

However, floating systems face significant engineering challenges compared with conventional bottom-fixed configurations \cite{RN16}. Operation in the near-surface regime exposes turbines to harsh marine environments. \citet{RN207} and \citet{Wang2026} showed that reduced hub submergence markedly alters hydrodynamic characteristics and amplifies wave-induced mechanical loads. \citet{RN208} and \citet{RN200} examined wave-induced performance fluctuations using numerical and experimental methods, respectively. Moreover, floating platforms experience hydrodynamic loading and mooring constraints that induce fully coupled six-degree-of-freedom (6-DoF) motions \cite{RN40}. These motions modify the local relative inflow, inducing load fluctuations that feed back into platform dynamics and create a nonlinear coupling between platform motion and energy conversion. Consequently, accurate prediction of hydrodynamic responses under combined wave--current conditions is crucial for design, control, and commercial viability.

To address these hydrodynamic complexities, researchers have developed various numerical methods, ranging from Blade Element Momentum Theory (BEMT) to high-fidelity Computational Fluid Dynamics (CFD) \cite{RN12}. As a computationally efficient approach, BEMT serves as a cornerstone for preliminary performance prediction in uniform flows \cite{RN49}. Nevertheless, its simplified assumptions restrict its ability to simulate transient dynamics and detailed wake evolution. In contrast, CFD methods have been widely adopted to resolve intricate three-dimensional flow fields, typically utilizing Reynolds-averaged Navier--Stokes (RANS) or Large Eddy Simulation (LES) for turbulence modeling. Within CFD, various rotor representation techniques are coupled depending on the required fidelity. The simplest approach integrates BEM-based load models, whereas the Blade Resolved Method (BRM) provides the highest fidelity by discretizing actual blade surfaces, albeit at a computational cost that is often prohibitive for engineering-scale problems \cite{RN209}. Alternatively, the Actuator Line Method (ALM) represents blades as rotating body forces \cite{RN30}, which can effectively predict turbine performance and capture unsteady wake structures around the blades.

Building upon these numerical techniques, extensive research has investigated the impact of platform motion on FHATTs. A commonly adopted approach is to impose prescribed motions on the turbine, with comprehensive reviews provided by \citet{RN13} and more recent contributions reported in \cite{RN20,RN25}. These studies have examined both individual and coupled 6-DoF motions, generally concluding that platform motion exerts a minimal effect on time-averaged turbine performance but significantly amplifies performance fluctuations. However, this approach fails to capture the inherent motion-load feedback loop. Wave-driven motion alters local inflow and turbine loads which in turn feed back into dynamics, creating a bidirectional coupling that cannot be resolved by such simplified simulation configurations.

Fully coupled investigations of floating tidal turbines remain limited. Using prescribed 6-DoF floater motions, \citet{RN24} coupled ANSYS AQWA with a modified BEMT code, identifying a ``cancellation effect'' between direct wave loads and motion-induced velocities. \citet{RN27} applied a similar approach to a dual-hull platform, demonstrating that phase interactions between waves and platform response can amplify or attenuate load fluctuations depending on the wave period. To capture detailed wake patterns, \citet{RN8} developed an unsteady ALM-based CFD method for a vertical-axis turbine on a three-pontoon platform, while \citet{RN1} and \citet{Tran2024} employed BRM with overset meshes under wave--current conditions. More recently, \citet{Cheng2026} investigated multi-turbine floating systems using coupled CFD and lumped-mass moorings, reporting that floating operation can increase power fluctuations at certain wave frequencies.

Recent experiments have revealed constructive interference in multi-turbine systems, where hydrodynamic interaction between adjacent rotors can enhance energy extraction \cite{RN14,RN189}. CFD studies have further examined floating twin-rotor turbines, showing that prescribed surge motion induces surge-frequency load fluctuations and wake modifications \cite{RN204,RN205}. However, these twin-rotor studies remain limited to prescribed motion and do not resolve the full feedback loop. An important knowledge gap thus persists in understanding multi-rotor floating tidal systems, where the coupling between platform motion, turbine loading, and inter-rotor interactions may produce physical mechanisms absent in single-rotor or prescribed-motion configurations.

\begin{figure}[!htbp]
    \centering
    \includegraphics[width=0.6\linewidth]{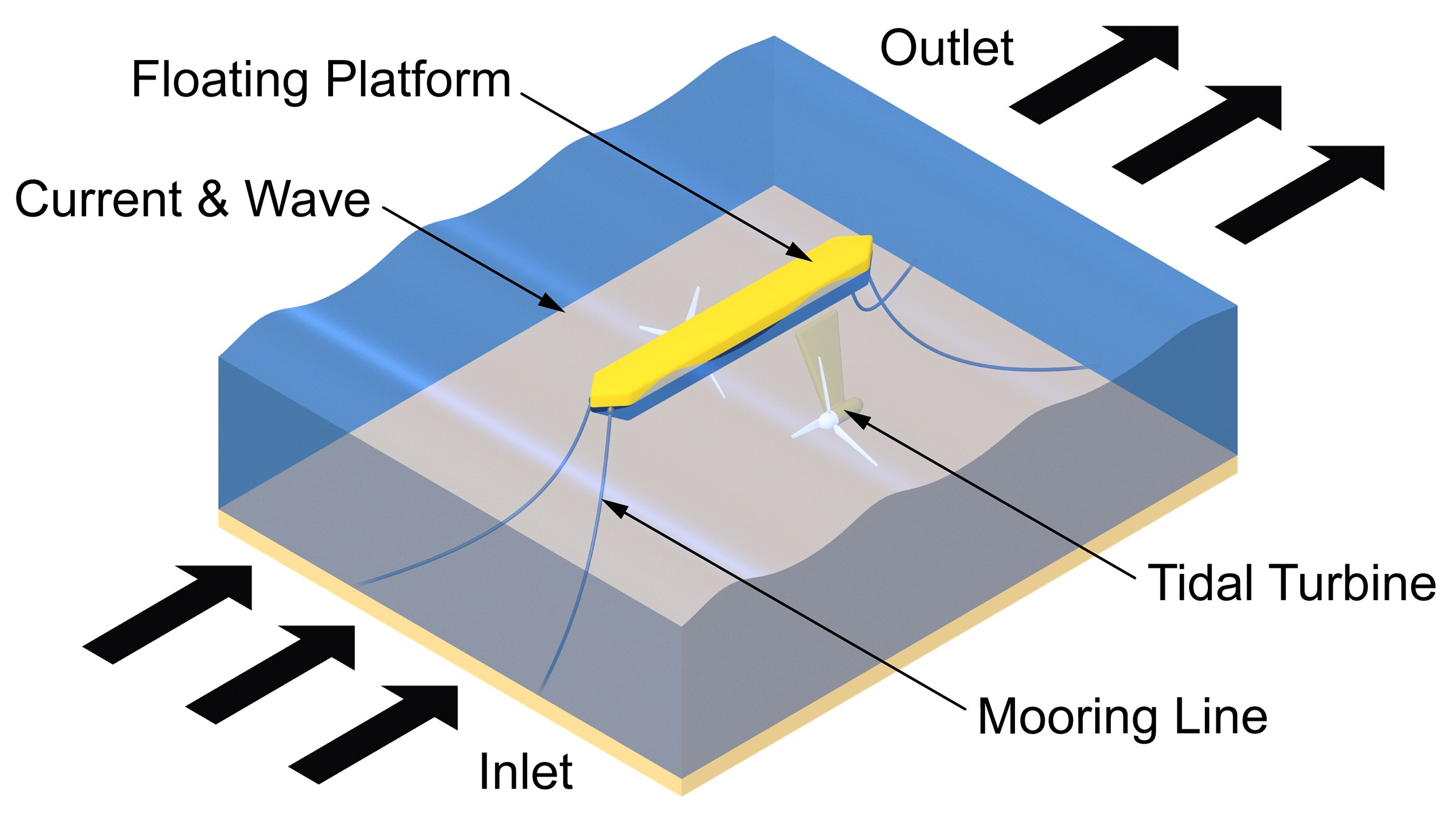}
    \caption{Schematic diagram of a dual-rotor FHATT system.}\label{fig:concept}
\end{figure}

To accurately predict the hydrodynamic response of FHATTs in a complex environment, this study develops a fully coupled CFD-based simulation framework capable of resolving the dynamic interactions among turbine hydrodynamic performance, platform motion, and mooring response. As illustrated in Figure~\ref{fig:concept}, the investigated system consists of a ship-shaped floating platform equipped with two lateral wings carrying side-by-side tidal turbines, restrained by four catenary mooring lines. Particular emphasis is placed on revealing the mutual influence between platform motion and turbine performance under combined wave--current conditions. The remainder of this paper is organized as follows. Section~2 outlines the numerical methods implemented in OpenFOAM. Section~3 describes the simulation setup and modeling assumptions. Section~4 examines the platform motion response, particularly the influence of turbine loading. Section~5 evaluates the overall turbine performance and employs spectral analysis to elucidate the underlying physical mechanisms. Finally, Section~6 summarizes the main conclusions of this study.

\section{Numerical Simulation} \label{sec2}

\subsection{Overall Framework} \label{sec2-1}

The numerical framework is developed within the open-source CFD platform OpenFOAM v2312 \cite{RN178}, employing the finite volume method and the volume-of-fluid (VOF) approach to simulate free-surface flows. The governing equations are formulated within the Reynolds-averaged Navier--Stokes (RANS) framework and are expressed as follows:
\begin{equation}
    \nabla \cdot \bm{u} = 0,
    \label{eq:mass-conservation}
\end{equation}
\begin{equation}
    \frac{\partial \alpha_w}{\partial t} + \nabla \cdot (\alpha_w \bm{u}) = 0,
    \label{eq:two-phase-transport}
\end{equation}
\begin{equation}
    \frac{\partial (\rho \bm{u})}{\partial t}
    + \nabla \cdot (\rho \bm{u} \bm{u})
    - \nabla \cdot \left( \mu \nabla \bm{u} + \bm{\tau}_t \right)
    = - \nabla p + \rho \bm{g} + \bm{f},
    \label{eq:momentum-conservation}
\end{equation}
where $\bm{u}$ denotes the velocity vector, $p$ is the pressure, $\alpha_w$ represents the water volume fraction ($\alpha_w = 0$ for air and $\alpha_w = 1$ for water), $\bm{\tau}_t$ is the Reynolds stress tensor, $\bm{g}$ is the gravitational acceleration, and $\bm{f}$ denotes the external body force. The density $\rho$ and dynamic viscosity $\mu$ of the two-phase mixture are defined as:
\begin{equation}
    \left\{
        \begin{aligned}
            \rho &= \alpha_w \rho_{\mathrm{water}} + (1 - \alpha_w) \rho_{\mathrm{air}} \\
            \mu &= \alpha_w \mu_{\mathrm{water}} + (1 - \alpha_w) \mu_{\mathrm{air}}
        \end{aligned}
    \right. .
\end{equation}

For turbulence closure, a stabilized $k$-$\omega$ SST model is employed. This model combines the advantages of the $k$-$\varepsilon$ formulation in the free stream and the $k$-$\omega$ model near walls. The stabilized variant proposed by \citet{RN37} mitigates the overestimation of turbulent viscosity by the standard model near the free surface, making it suitable for wave--current simulations.

To capture the coupled dynamics of the floating tidal turbine system, several additional numerical modules are integrated. The \textit{waves2Foam} solver \cite{RN179} is employed to generate combined wave--current inflow conditions, in which a relaxation zone technique is applied to suppress wave reflections at the domain boundaries. Mooring system dynamics are simulated using \textit{MoorDyn v2} \cite{RN184,RN203}, which is based on the lumped-mass method. To achieve a balance between computational accuracy and efficiency, the Actuator Line Method (ALM) is adopted to represent the tidal turbine blades. In addition, the native overset interpolation algorithm in OpenFOAM is extended to support the ALM implemented within the moving overset mesh.

\begin{figure}[!htbp]
    \centering
    \includegraphics[width=\linewidth]{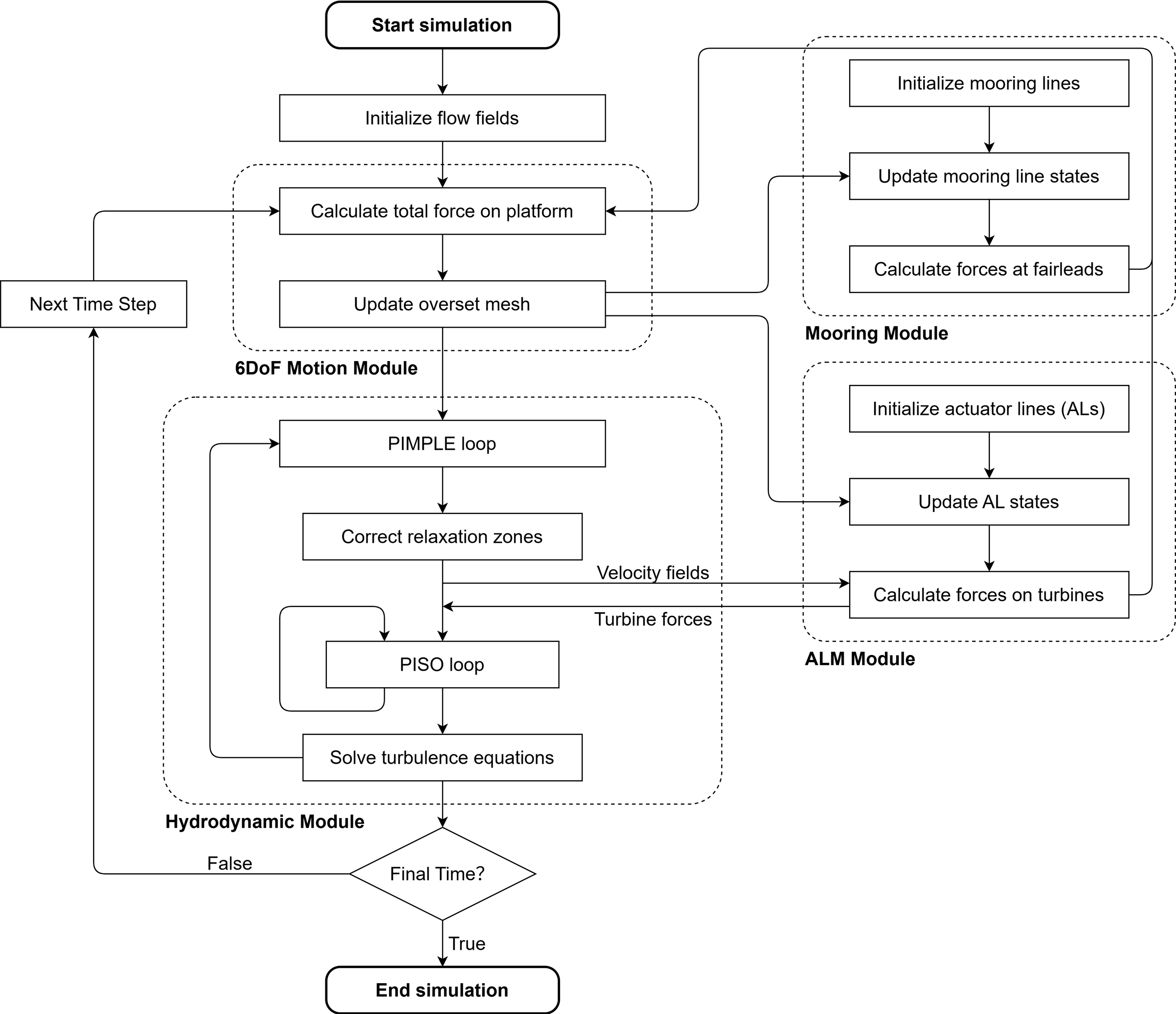}
    \caption{Flowchart of the fully coupled CFD simulation framework.}\label{fig:flowchart}
\end{figure}

An overview of the computational workflow is presented in Figure~\ref{fig:flowchart}. At each time step, the 6-DoF module combines the hydrodynamic, mooring, and turbine loads to update the platform motion and overset mesh. The updated state is then relayed back to the mooring and ALM modules to synchronize the positions and velocities of the mooring lines and actuator elements. The hydrodynamic module advances the governing equations via the outer PIMPLE loop. Within each iteration, relaxation zones are corrected, and the velocity field is exchanged with the ALM module to compute turbine body forces for the momentum equations. The inner PISO pressure--velocity coupling and turbulence equations are subsequently solved, completing the two-way coupling among the fluid, turbine, mooring, and platform models.

\subsection{Actuator Line Method} \label{sec2-2}

The Actuator Line Method (ALM) implementation in this study is based on \textit{turbinesFoam} \cite{RN35} and its floating motion extension developed by \citet{RN33}. To address the specific requirements of FHATT modeling, the framework has been extended to enable multi-rotor simulations, overset mesh coupling, and improved computational efficiency.

\begin{figure}[!htbp]
    \centering
    \includegraphics[width=0.6\linewidth]{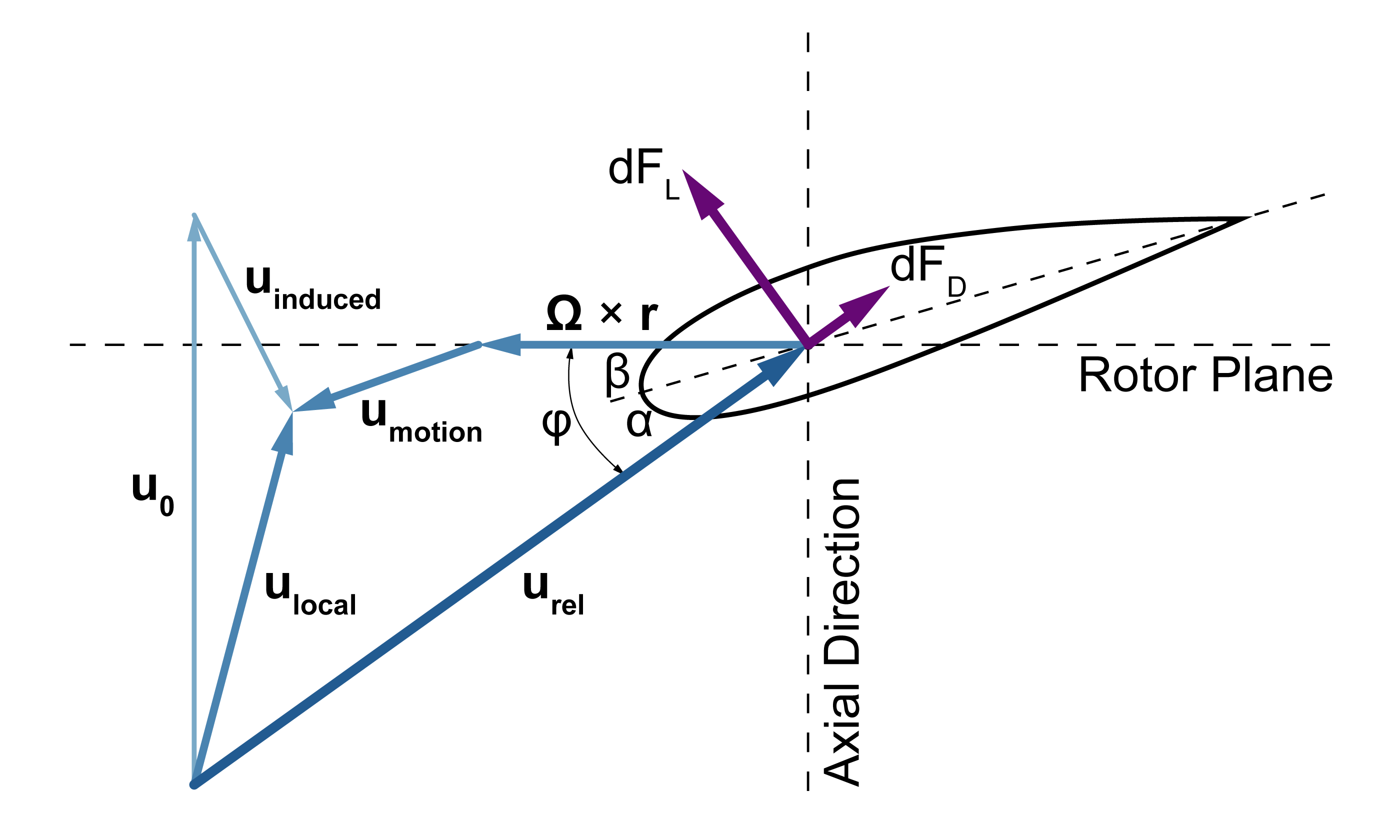}
    \caption{Schematic of force decomposition and local relative velocity at an actuator-line element. The angles $\alpha$, $\beta$, and $\phi$ denote the angle of attack, blade pitch angle, and inflow angle, respectively.}\label{fig:airfoil}
\end{figure}

In ALM, each turbine blade is discretized into a series of actuator line elements distributed along the blade span. The hydrodynamic forces acting on each element are evaluated locally using two-dimensional airfoil theory, as illustrated in Figure~\ref{fig:airfoil}. The sectional loads are decomposed into lift and drag components according to the local flow direction, while spanwise radial forces are neglected. The differential lift force magnitude $\mathrm{d}F_L$ and drag force magnitude $\mathrm{d}F_D$ are expressed as:

\begin{equation}
    \left\{
        \begin{aligned}
            \mathrm{d}F_L &= \frac{1}{2} \rho u_{\mathrm{rel}}^2 \, c \, C_L \, \mathrm{d}r \\
            \mathrm{d}F_D &= \frac{1}{2} \rho u_{\mathrm{rel}}^2 \, c \, C_D \, \mathrm{d}r
        \end{aligned}
        \label{eq:alm}
    \right. ,
\end{equation}
where $u_{\mathrm{rel}} = |\bm{u}_{\mathrm{rel}}|$ is the magnitude of the local relative velocity at the blade element; $c$ is the local chord length; $C_L$ and $C_D$ are the steady sectional lift and drag coefficients, respectively; and $\mathrm{d}r$ is the spanwise length of the blade element. The local relative velocity vector accounts for the combined effects of the ambient flow field, blade rotation and platform motion, which is defined as:
\begin{equation}
    \bm{u}_{\mathrm{rel}} = \bm{u}_{\mathrm{local}} - ( \bm{u}_{\mathrm{motion}} + \bm{\Omega} \times \bm{r} ),
    \label{eq:coupled}
\end{equation}
where $\bm{u}_{\mathrm{local}}$ is the local flow velocity interpolated from the surrounding computational cells, $\bm{u}_{\mathrm{motion}}$ represents the velocity induced by the platform motion, $\bm{\Omega}$ is the angular velocity of the rotor, and $\bm{r}$ is the position vector of the blade element relative to the rotor center. It should be noted that all these components are projected onto the plane of the blade section.

The lift and drag coefficients are corrected using Shen's classical model \cite{RN32} to account for tip and root losses, without additional unsteady sectional corrections (e.g., dynamic stall or added mass). The resulting sectional forces are then introduced into the flow field as momentum source terms. To ensure numerical stability, a Gaussian smearing function is employed to smoothly distribute the forces onto the surrounding grid cells with the Gaussian width set to twice the local grid size.


\subsection{Enabling ALM in Overset} \label{sec2-3}

The overset mesh technique employs overlapping grids to handle complex geometries and large-amplitude motions. In OpenFOAM, cells are classified as calculated, blocked (holes), or interpolated so that equations on different meshes can be solved simultaneously. Hole identification, a critical step in this process, normally relies on resolved solid walls. However, actuator lines are represented by distributed body forces rather than resolved walls. Consequently, the standard algorithm cannot recognize them, preventing the interpolation boundary from enclosing the ALM region and correctly transferring their influence to the background mesh. Previous studies have therefore generally kept actuator lines outside the overset region. For example, floating wind-turbine simulations typically restrict the overset mesh to support struts and retain the rotor in the background grid.

\begin{figure}[!htbp]
    \centering
    \includegraphics[width=\linewidth]{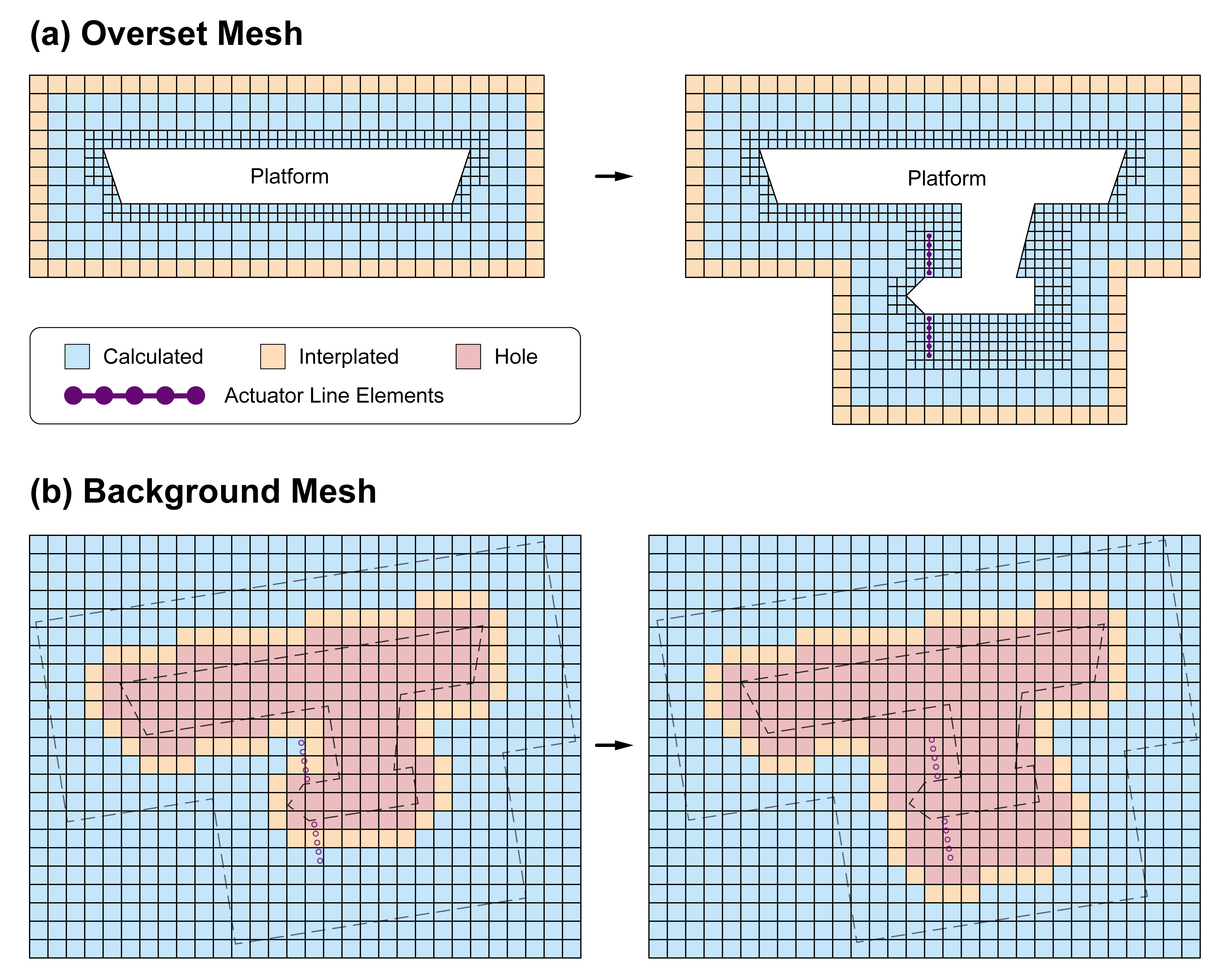}
    \caption{Principle of the ALM-embedded overset mesh approach. (a) ALM applied within the overset mesh; (b) expanded hole region enclosing the actuator line elements in the background mesh.}\label{fig:overset}
\end{figure}

To overcome this limitation, this study develops an ALM-embedded overset algorithm. As illustrated in Figure~\ref{fig:overset}, the actuator lines are integrated within the overset mesh alongside the resolved platform, while the hole region in the background mesh is enlarged to fully enclose their swept volume. More specifically, the overset mesh module accepts a user-defined auxiliary hole region specified as a \texttt{cellSet}, generated with the OpenFOAM \textit{topoSet} utility to cover the actuator-line swept volume and merged automatically with the wall-based hole region. This extension enables the actuator lines and connecting structures to coexist in one moving overset mesh, capturing the coupled interactions between blade loading and realistic platform geometry. For the present dual-rotor system, this capability is particularly important because the side wings and nacelles can introduce strong hydrodynamic damping and flow non-uniformity, which directly affect platform motion and turbine response.

Additionally, the overset mesh motion solver receives the turbine reaction loads computed by the ALM module and includes them in the 6-DoF platform motion equations. The governing equations solved by the motion solver are given by:
\begin{equation}
\left\{
    \begin{aligned}
        &m \frac{d^2\bm{x}_c}{dt^2} = \bm{F}_g + \bm{F}_h + \bm{F}_m + \bm{F}_t \\
        &\bm{I} \frac{d^2\bm{\theta}}{dt^2} + \frac{d\bm{\theta}}{dt} \times \left(\bm{I} \cdot \frac{d\bm{\theta}}{dt}\right) = \bm{M}_h + \bm{M}_m + \bm{M}_t
    \end{aligned}
\right. ,
\end{equation}
where $m$ denotes the total mass of the floating platform, $\bm{I}$ is the moment of inertia tensor, $\bm{x}_c$ represents the translational displacement of the center of gravity, and $\bm{\theta}$ denotes the angular rotation vector of the rigid body. The symbols $\bm{F}$ and $\bm{M}$ correspond to the resultant external forces and moments, respectively, with subscripts $g$, $h$, $m$, and $t$ indicating contributions from gravity, hydrodynamic loads computed by the fluid solver, mooring line tensions, and turbine reaction loads obtained via ALM.

\section{Numerical Setup} \label{sec3}

\subsection{Model Configuration} \label{sec3-1}

\begin{figure}[!htbp]
    \centering
    \includegraphics[width=\linewidth]{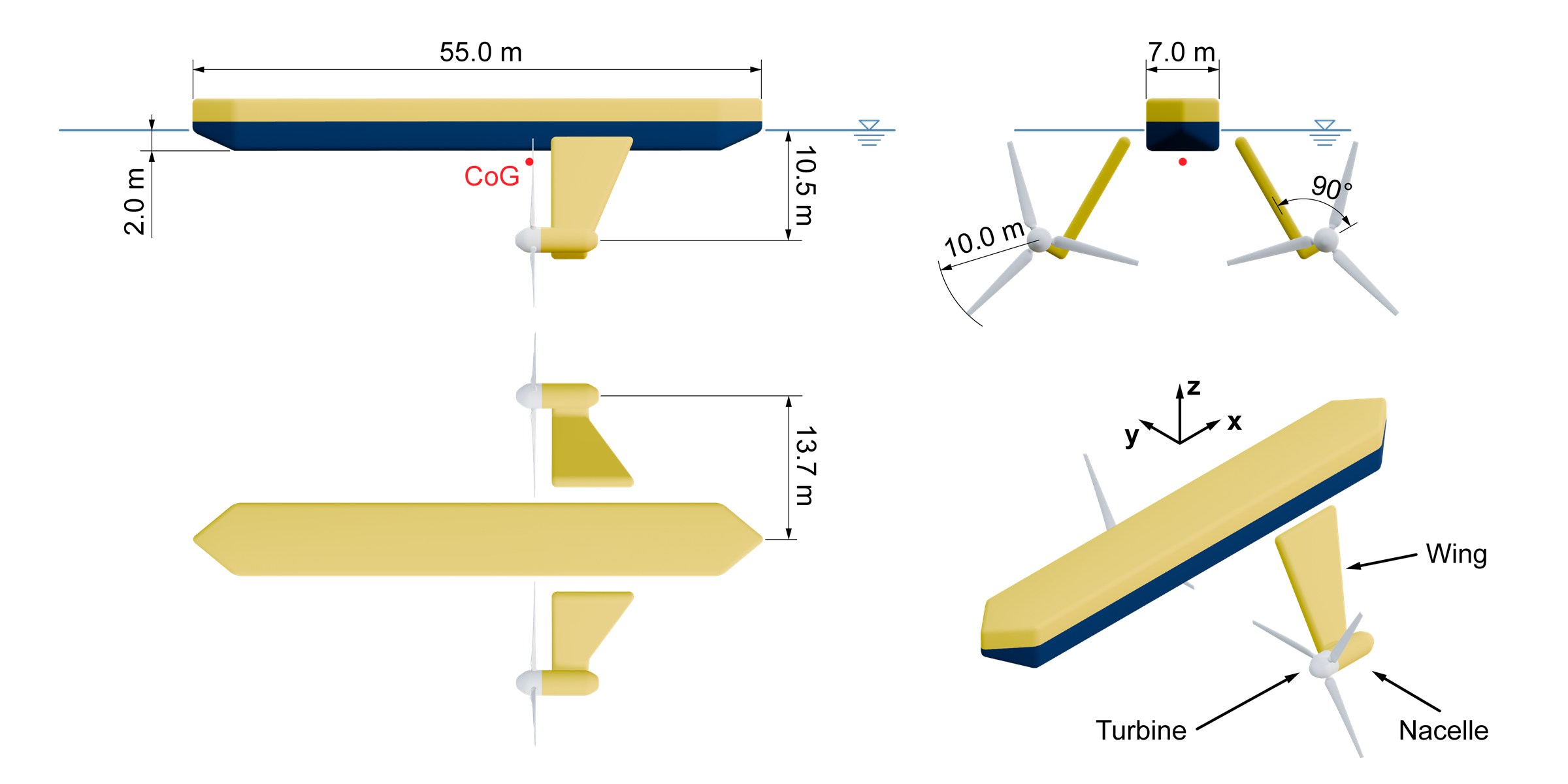}
    \caption{Three-view and isometric drawings of the floating tidal energy platform.}\label{fig:platform}
\end{figure}

The numerical study considers a ship-shaped floating tidal energy platform consisting of a main hull, two side wings, and turbine nacelles. Three-view illustrations of the platform and the coordinate axes are presented in Figure~\ref{fig:platform}, with the global origin located at the center of the mooring system on the still waterline. The principal dimensions are selected with reference to the commercial O2 platform, giving a hull length of $55.0$ m, a beam of $7.0$ m, and an operational draft of $2.0$ m. The total displaced mass of the platform is $850$ t, and the center of gravity (CoG) is located $3.0$ m below the waterline. To accommodate bidirectional tidal currents, a fully symmetric four-point catenary mooring system is adopted in a water depth of $h = 30.0$ m. Other major platform and mooring parameters are summarized in Table~\ref{tab:configuration}, and the natural periods of the coupled system in the primary degrees of freedom are presented in \ref{app:free-decay-period}.

\begin{table}[!htbp]
\centering
\caption{Principal parameters of the floating platform and mooring system.}\label{tab:configuration}
\begin{tabular*}{\linewidth}{llll}
    \hline
    Platform parameter & Value & Mooring parameter & Value\\
    \hline
    Waterplane area & $355.0$ m$^2$ & Line length & $215$ m \\
    Lateral wing span & $13.3$ m & Line diameter & $120$ mm \\
    Lateral wing thickness & $1.2$ m & Fairlead coordinates & $(\pm 24.0, \pm 2.0, -1.0)$ m \\
    Nacelle diameter & $2.4$ m & Anchor coordinates & $(\pm 210.0, \pm 90.0, -30.0)$ m \\
    Hub depth & $10.5$ m & Segments per line & $80$ \\
    Radius of gyration in roll & $7.0$ m & Mass per unit length & $288$ kg/m \\
    Radius of gyration in pitch & $13.0$ m & Axial stiffness ($EA$) & $1.233 \times 10^9$ N \\
    Radius of gyration in yaw & $15.0$ m & Bending stiffness ($EI$) & $0$ N\,m$^2$ \\
    \hline
\end{tabular*}
\end{table}

The side wings extend laterally from the main hull to support two counter-rotating horizontal-axis tidal turbines, while also providing additional buoyancy and stability. Each turbine has a rotor diameter of $D = 20.0$ m, a hub depth of $10.5$ m, a blade pitch angle of $20\degree$, a rated power of approximately $600$ kW, and a prescribed tip-speed ratio of $\mathrm{TSR} = 6.0$. The blades employ the NACA 63-8xx airfoil series, and their spanwise chord and twist distributions are scaled from the experimental turbine reported by \citet{RN26}. Each blade is discretized into $36$ spanwise actuator-line elements, with the sectional lift and drag coefficients recalculated using XFOIL~\cite{RN182} at a representative operating Reynolds number of $\mathrm{Re} = 5.0 \times 10^6$. The key non-dimensional performance parameters used throughout this study are defined as:
\begin{align}
    &\mathrm{TSR} = \frac{\Omega R}{u_0}, \\
    &C_p = \frac{Q \Omega}{\frac{1}{2} \rho A u_0^3}, \\
    &C_t = \frac{T}{\frac{1}{2} \rho A u_0^2},
\end{align}
where $Q$ is the rotor torque, $T$ is the thrust force, $R$ denotes the rotor radius, $A$ is the rotor-swept area, and $u_0$ represents the free-stream velocity.

\subsection{Simulation Cases} \label{sec3-2}

The simulations are performed under combined wave--current conditions representative of China's Zhoushan Archipelago, a leading candidate site for floating tidal energy deployment \cite{RN206}. Tidal channels in this region are characterized by strong currents ($u_0 = 1.5$--$3.0$ m/s) and relatively mild wave conditions, with typical wave periods ranging from $3$--$6$ s and significant wave heights generally below $1.5$ m. Based on these site characteristics, the present study adopts a representative current velocity of $u_0 = 2.0$ m/s, a regular wave height of $H = 1.0$ m, and wave periods $T_w$ of $3.0$, $4.0$, and $5.0$ s. Due to the strong current and weak wave conditions, only co-directional wave--current scenarios are considered.

Seven simulation cases are designed to examine the effects of wave loading and platform motion on turbine performance, as summarized in Table~\ref{tab:cases}. Case~1 serves as the current-only baseline for the fixed platform. Cases~2--4 introduce regular waves with three different periods to quantify wave-induced loading on a fixed platform. Finally, Cases~5--7 evaluate the added influence of platform motion under otherwise identical wave conditions. Each case is run for $300$ s, with a maximum time step of $\Delta t = 0.005$ s for the pure current case and $T_w/1000$ for combined wave--current cases. To accelerate convergence toward a dynamic equilibrium state, the initial platform surge displacement is set to $x_0 = 5.0$ m.

\begin{table}[!htbp]
\centering
\caption{Summary of simulation cases.}\label{tab:cases}
\begin{tabular}{clll}
    \hline
    Case & Foundation & Inflow & Note \\
    \hline
    1 & Fixed    & Current        &  baseline \\
    2 & Fixed    & Current + Wave &  $T_w = 3.0$ s \\
    3 & Fixed    & Current + Wave &  $T_w = 4.0$ s \\
    4 & Fixed    & Current + Wave &  $T_w = 5.0$ s \\
    5 & Floating & Current + Wave &  $T_w = 3.0$ s \\
    6 & Floating & Current + Wave &  $T_w = 4.0$ s \\
    7 & Floating & Current + Wave &  $T_w = 5.0$ s \\
    \hline
\end{tabular}
\end{table}

\subsection{Grid Generation} \label{sec3-3}

\begin{figure}[!htbp]
    \centering
    \includegraphics[width=\linewidth]{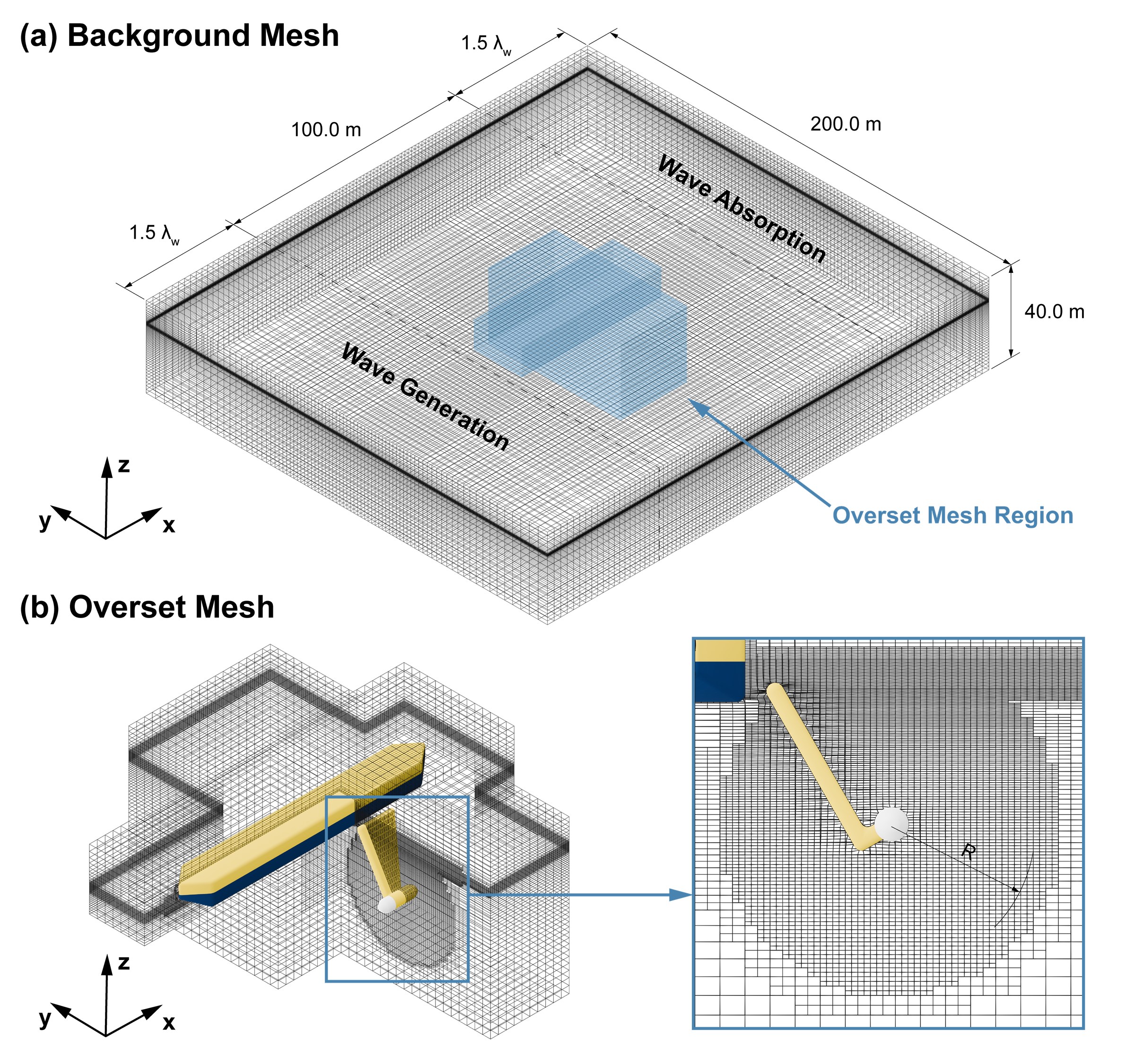}
    \caption{Computational mesh: (a) background mesh with the overset region marked (Case~6) and (b) overset mesh with local refinement around the platform and rotor-swept regions.}\label{fig:mesh}
\end{figure}

The full-scale computational domain is defined as a rectangular volume, as illustrated in Figure~\ref{fig:mesh}(a). The lateral extent is $200.0$ m to limit blockage effects, while the vertical extent is $40.0$ m, comprising a $30.0$ m water depth and a $10.0$ m atmospheric region above the still water level. In the streamwise direction, a $100.0$ m central region is bounded by symmetric wave generation and absorption relaxation zones, each extending $1.5$ wavelengths at the inlet and outlet. To accurately resolve the wave field, the mesh is vertically refined near the free surface, providing at least 10 cells per wave height ($H$) and 50 cells per wavelength ($\lambda_w$).

The overset mesh is generated using \textit{snappyHexMesh} to resolve the platform and near-rotor region. As shown in Figure~\ref{fig:mesh}(b), it consists of two intersecting box-shaped regions. The first box encloses the platform hull with dimensions of $70 \times 24 \times 13$ m. The second box encloses the side wings, nacelles, and the swept regions of both turbines, measuring $33 \times 68 \times 34$ m. Within the overset domain, the base cell size is approximately $1.7$ m. To ensure consistency across the overlapping meshes, the same free-surface refinement criterion is adopted. Two further levels of mesh refinement are applied around the platform surfaces and within regions extending $3.0$ m upstream and $8.0$ m downstream of the rotor plane. Consequently, the final mesh resolution in the rotor-swept region is finer than $R/24$.

Finally, the wave--current field and ALM validations, together with the grid-independence assessment, are consolidated in \ref{app:numerical-validation}. These studies verify the adopted numerical configuration and support the selection of the final mesh, which consists of approximately 3.3 million cells.

\section{Platform Motion Response} \label{sec4}

This section first presents a representative case to illustrate the fundamental flow field features, and then examines the platform motion characteristics and the impact of turbine loading on the platform response.

\subsection{Typical Case} \label{sec4-1}

\begin{figure}[!htbp]
  \centering
  \includegraphics[width=\linewidth]{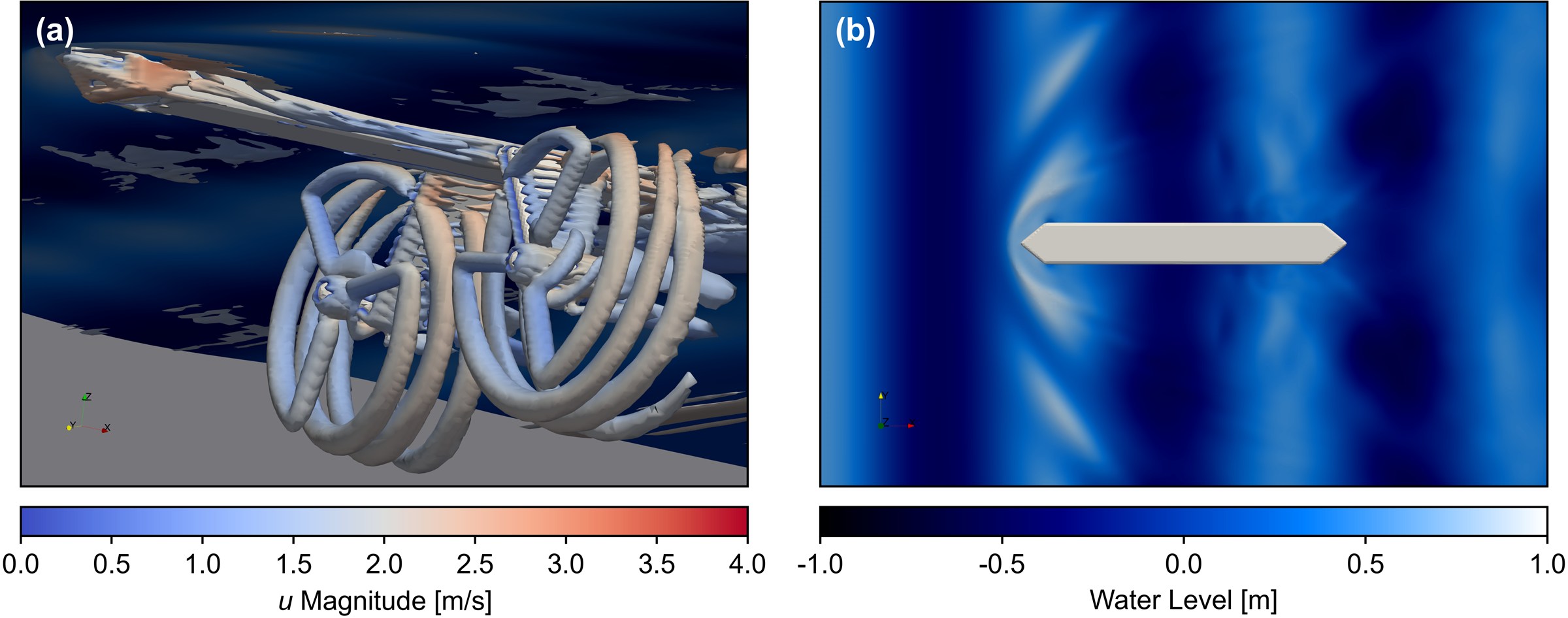}
  \caption{Flow field visualization for the Case~6 simulation at $t = 250$ s: (a) Q-criterion iso-surface ($Q = 0.01\ \mathrm{s}^{-2}$) colored by velocity magnitude; (b) free-surface elevation.}\label{fig:visualization}
\end{figure}

Case~6 is selected to represent the three floating conditions because its intermediate wave period produces moderate motions in all dominant degrees of freedom. In the instantaneous flow fields shown in Figure~\ref{fig:visualization}, the Q-criterion iso-surface captures the near-rotor helical tip and root vortices, and the resolved free surface exhibits the platform-induced diffraction waves. Although the vortices gradually dissipate as the downstream mesh coarsens, this is acceptable because the far wake is beyond the scope of the present study.

\begin{figure}[!htbp]
  \centering
  \includegraphics[width=0.9\linewidth]{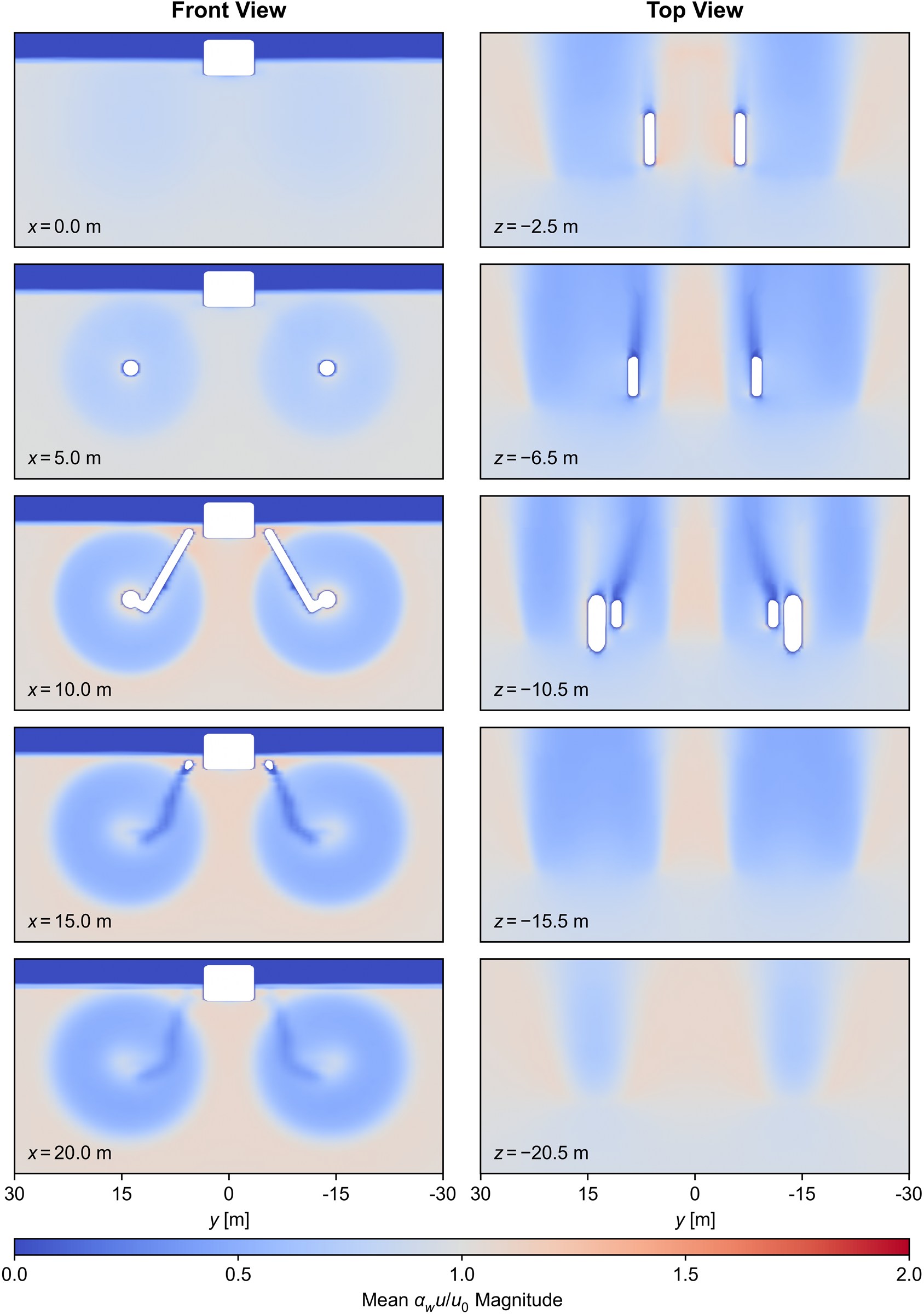}
  \caption{Time-averaged near-rotor flow field for Case~6 in the overset frame, illustrating front-view and top-view cross-sections at various locations.}\label{fig:fields_visualization}
\end{figure}

Figure~\ref{fig:fields_visualization} presents the time-averaged near-rotor velocity field for Case~6 in the body-fixed overset frame, since platform motion precludes meaningful averages in the background-fixed frame. Because the platform motion amplitudes are small relative to the rotor scale (see Section~\ref{sec4-2}), the resulting mean field closely approximates the steady flow viewed from the platform.

The front-view sections span from $x = 0.0$ to $x = 20.0$ m, with the rotor plane near $x = 5.3$ m. Upstream flow induction over $x = 0.0$--$5.0$ m reduces the swept-area velocity to about $0.8u_0$. At $x = 10.0$ m, two nacelle-centered wake cores develop, where velocity falls below $0.6u_0$. Farther downstream, these wakes expand and merge laterally as the core velocity recovers to approximately $0.6$--$0.7u_0$. Meanwhile, flow accelerates to $1.2$--$1.4u_0$ through the inter-rotor gaps and around the outer wake boundaries, indicating the blockage effects induced by the platform and turbines.

The top-view sections extend from $z = -2.5$ m, just below the hull keel, to $z = -20.5$ m, near the lower rotor-swept region, with the hub center located at $z = -10.5$ m. At hub height, a relative high-velocity region appears near the nacelle due to the cylindrical profile of the blade root that generates minimal resistance. Above the hub ($z = -2.5$ and $-6.5$ m), the platform side wings are resolved, shedding a pronounced wake.

These cross-sections reveal substantial spatial non-uniformity in the near-rotor flow field, with velocity variations exceeding $40$\% of $u_0$ across the rotor-swept area. This underscores the necessity of spatially resolved CFD methods for accurately predicting turbine loads and platform response.

\begin{figure}[!htbp]
  \centering
  \includegraphics[width=\linewidth]{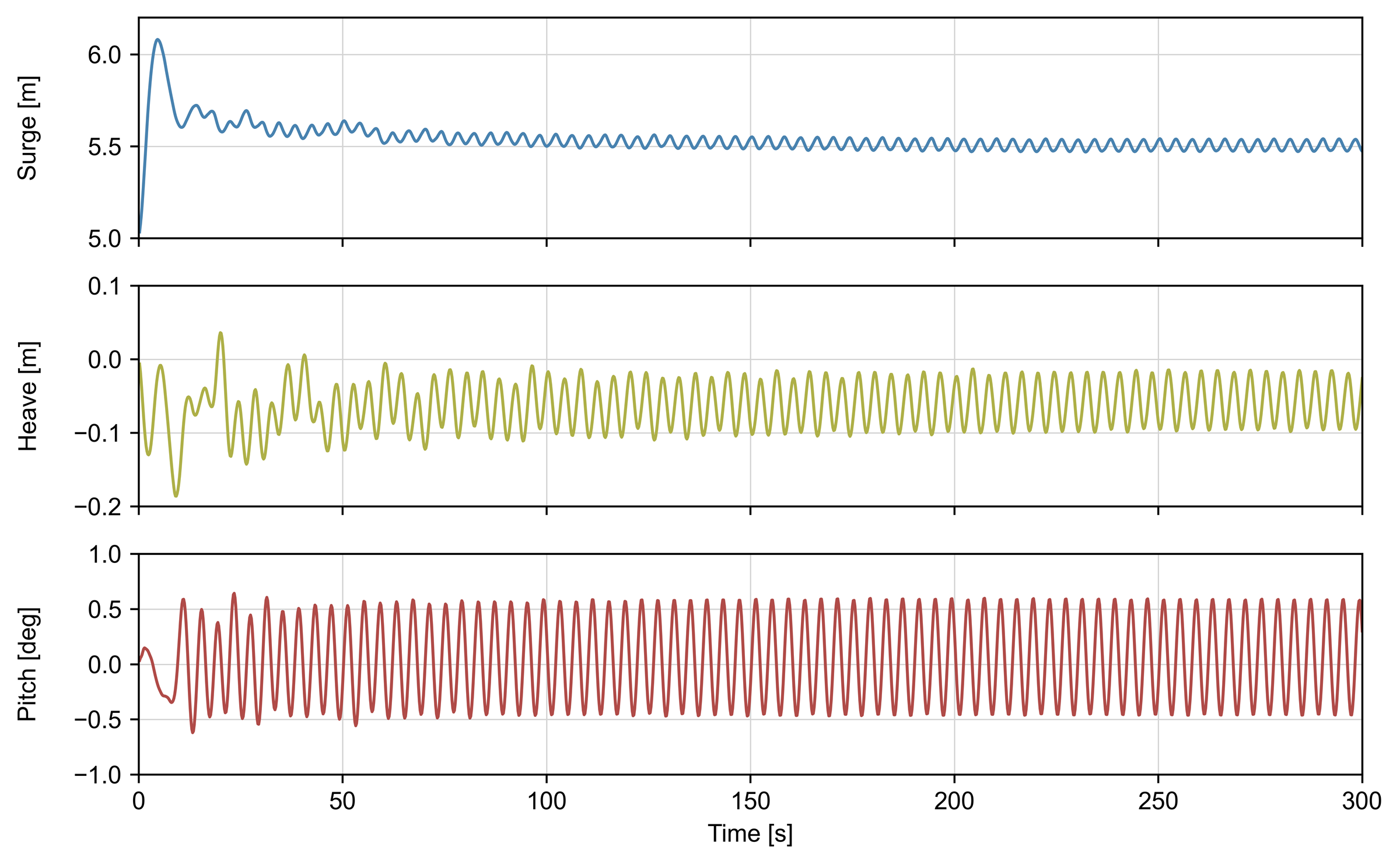}
  \caption{Time histories of surge, heave, and pitch for Case~6 ($0 \leq t \leq 300$ s).}\label{fig:motion_time}
\end{figure}

Figure~\ref{fig:motion_time} further shows the Case~6 time histories of surge, heave, and pitch, while the amplitudes of sway, roll, and yaw remain below $5$\% of the corresponding dominant motions. Surge has a clear mean offset and an oscillation at the incident wave frequency $f_w = 1/T_w$, whereas heave and pitch oscillate mainly about their mean positions at $f_w$. All three dominant motions reach equilibrium before $t = 200$ s, supporting the subsequent analysis window of $200 < t \leq 300$ s and confirming $f_w$ as the primary response frequency.

\subsection{Mean Offsets and Wave-Frequency Amplitudes of Platform Motions} \label{sec4-2}

Table~\ref{tab:motion_statistics} summarizes the equilibrium-state means and wave-frequency amplitudes of the dominant motions. The response at $f_w$ increases with wave period, particularly in pitch, but remains moderate in all floating cases. The negligible pitch response in Case~5 is attributed to its short wavelength, approximately $0.4$ times the platform length, which weakly excites the global pitch mode.

\begin{table}[!htbp]
\centering
\caption{Mean values and wave-frequency amplitudes of the dominant platform motions over the equilibrium state.}
\label{tab:motion_statistics}
\begin{tabular}{lrrrrrr}
\hline
\multirow{2}{*}{Case}
& \multicolumn{3}{c}{Mean motion}
& \multicolumn{3}{c}{Amplitude at $f_w$} \\
\cline{2-7}
& Surge [m] & Heave [m] & Pitch [\degree]
& Surge [m] & Heave [m] & Pitch [\degree] \\
\hline
5 & 5.59 & -0.056 & 0.004 & 0.019 & 0.028 & 0.002 \\
6 & 5.50 & -0.057 & 0.060 & 0.033 & 0.040 & 0.527 \\
7 & 5.47 & -0.061 & 0.087 & 0.075 & 0.087 & 0.853 \\
\hline
\end{tabular}
\end{table}

To identify the motion drivers, the generalized loads are separated into two components: platform loads and turbine loads. The platform loads are obtained by integrating pressure and viscous stresses over the platform surfaces, and the turbine loads represent the dual-rotor forces and moments computed by the ALM. Table~\ref{tab:load_statistics} summarizes the results, with moments referenced to the instantaneous platform center of gravity.

\begin{table}[!htbp]
\centering
\caption{Mean values and wave-frequency amplitudes of platform and turbine loads.}
\label{tab:load_statistics}
\setlength{\tabcolsep}{4pt}
\begin{tabular}{llrrrrrr}
\hline
\multirow{2}{*}{Component}
& \multirow{2}{*}{Case}
& \multicolumn{3}{c}{Mean load}
& \multicolumn{3}{c}{Amplitude at $f_w$} \\
\cline{3-8}
&
& Surge [kN]
& Heave [kN]
& Pitch [kN\,m]
& Surge [kN]
& Heave [kN]
& Pitch [kN\,m] \\
\hline
\multirow{3}{*}{Platform}
& 5 & 60.1 & 9202 & 25660 & 86.7 & 137.2 & 994 \\
& 6 & 59.6 & 9192 & 24988 & 99.2 & 104.2 & 5452 \\
& 7 & 59.1 & 9190 & 24725 & 49.6 & 161.1 & 5061 \\
\hline
\multirow{3}{*}{Turbine}
& 5 & 1122 & -3.7 & -8568 & 40.8 & 1.3 & 140 \\
& 6 & 1083 & -4.1 & -8289 & 21.9 & 7.8 & 511 \\
& 7 & 1067 & -4.3 & -8160 & 56.4 & 16.5 & 953 \\
\hline
\end{tabular}
\end{table}

In all cases, the mean turbine surge force exceeds $1000$ kN, over an order of magnitude larger than the mean platform surge load ($\sim 60$ kN). This comparison confirms that the mean surge offset is governed primarily by the balance between turbine thrust and the mooring restoring force. For surge fluctuations, the turbine and platform load amplitudes are comparable (tens of kN), indicating that both contribute meaningfully to the surge response at $f_w$.

In contrast, the heave and pitch motions at $f_w$ are dominated by the platform loads. The platform heave load amplitudes ($104.2$--$161.1$ kN) are about one to two orders of magnitude larger than the turbine contributions ($1.3$--$16.5$ kN). Similarly, the platform pitch moment amplitudes ($994$--$5452$ kN\,m) exceed those of the turbine loads ($140$--$953$ kN\,m) by a factor of more than five. These platform load amplitudes do not increase monotonically with wave period. Nevertheless, the resulting heave and pitch motions grow substantially from Case~5 to Case~7 as the longer wave periods approach the natural periods of the coupled platform--mooring system ($T_{\mathrm{heave}} = 5.5$ s and $T_{\mathrm{pitch}} = 4.9$ s in \ref{app:free-decay-period}). Consequently, for heave and pitch, turbine loads act primarily as feedback rather than excitation sources.

\subsection{Influence of Turbine Loading on Platform Motion} \label{sec4-3}

The dynamic interactions are further quantified from an energy transfer perspective. Regarding the wave-induced motions of the floating platform, the energy input from wave excitation is eventually balanced by hydrodynamic damping, leading to a dynamic equilibrium state. The influence of additional turbine loads can be characterized as a competition between two mechanisms. First, the rotating blades intercept wave-induced velocity oscillations, generating unsteady turbine loads at $f_w$ that act as an additional excitation source for the platform. Second, platform motion induces relative flow between the blades and the surrounding fluid, producing hydrodynamic forces that resist the motion and thereby function as damping.

To identify the dominant mechanism and determine whether the turbine loads amplify or attenuate platform motions, the mean work rates associated with the turbine loads are evaluated for the three dominant degrees of freedom:
\begin{equation}
    \left\{
    \begin{aligned}
        \overline{P}_{\mathrm{surge}}
        &= \left\langle F_x(t)u_x(t) \right\rangle \\
        \overline{P}_{\mathrm{heave}}
        &= \left\langle F_z(t)u_z(t) \right\rangle \\
        \overline{P}_{\mathrm{pitch}}
        &= \left\langle M_y(t)\omega_y(t) \right\rangle
    \end{aligned}
    \right. ,
    \label{eq:work_rate}
\end{equation}
where $F_x$ and $F_z$ are the turbine-induced force components in surge and heave, $M_y$ is the turbine-induced pitch moment, and $u_x$, $u_z$, and $\omega_y$ are the corresponding platform velocities. The angle brackets $\langle\cdot\rangle$ denote time averaging over complete wave cycles in the equilibrium state ($201 < t \leq 300$ s for Case~5 and $200 < t \leq 300$ s for Cases~6 and~7). A positive $\overline{P}$ indicates that the turbine load supplies mechanical energy to the corresponding platform motion, whereas a negative value indicates energy extraction and therefore a damping contribution.

\begin{figure}[!htbp]
    \centering
    \includegraphics[width=0.6\linewidth]{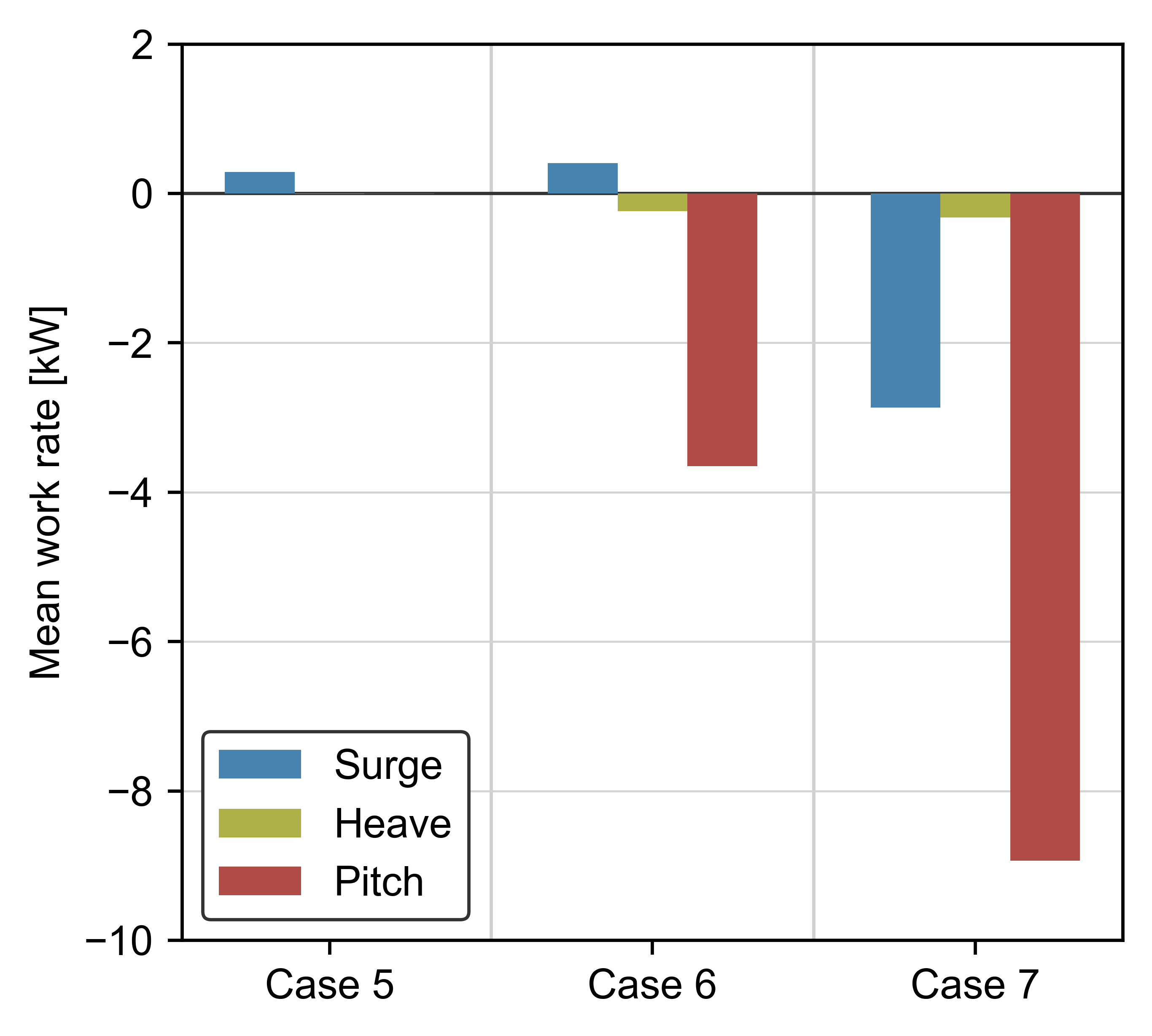}
    \caption{Mean work rate contributed by turbine loads in surge, heave, and pitch over the equilibrium state.}
    \label{fig:work_rate}
\end{figure}

Figure~\ref{fig:work_rate} shows that $|\overline{P}_{\mathrm{heave}}|$ remains below $0.5$ kW in all cases, consistent with the small turbine heave loads in Table~\ref{tab:load_statistics}. The dominant energy transfer occurs in surge and pitch. In Case~5, the minimal pitch motion leaves $\overline{P}_{\mathrm{pitch}}$ near zero, whereas $\overline{P}_{\mathrm{surge}}$ is slightly positive at approximately $+0.29$ kW. As the wave period increases, the growing pitch motion drives $\overline{P}_{\mathrm{pitch}}$ to approximately $-3.65$ kW in Case~6 and $-8.94$ kW in Case~7, indicating effective damping. Meanwhile, $\overline{P}_{\mathrm{surge}}$ remains slightly positive in Case~6 at approximately $+0.40$ kW before becoming negative in Case~7 at approximately $-2.87$ kW.

Overall, turbine loads predominantly extract mechanical energy from platform pitch motion, with surge also becoming negative under the longest wavelength. The exceptions are surge in Cases~5 and~6, where relatively small surge velocities allow wave-induced thrust fluctuations to produce a positive work rate. As the wavelength increases, platform motion amplitudes grow and the damping effect intensifies, with pitch serving as the primary pathway for energy dissipation.

\section{Turbine Performance Analysis} \label{sec5}

Building on the platform motion characteristics, this section compares $C_p$ and $C_t$ and uses spectral analysis to explain the coupled effects of platform motion and wave loading on turbine performance.

\subsection[Means and Fluctuations of Cp and Ct]{Means and Fluctuations of \texorpdfstring{$C_p$}{Cp} and \texorpdfstring{$C_t$}{Ct}} \label{sec5-1}

To evaluate turbine performance, the mean values and two standard deviations ($2\sigma$) of a single turbine are employed as metrics. Before evaluating the wave--current cases, the current-only baseline (Case~1) is first characterized. Its time-averaged coefficients are $C_p \approx 0.513$ and $C_t \approx 0.823$. These relatively high values are primarily attributed to the shallow water depth relative to the rotor diameter ($D = 2/3\,h$), which induces local blockage effects and increases the effective inflow velocity \cite{RN210}. Moderate baseline fluctuations are also observed. Thus, Case~1 serves as the reference condition for isolating the additional effects of wave loading and platform motion in the following comparisons.

\subsubsection{Rotor-Level Performance}

\begin{figure}[!htbp]
\centering
  \includegraphics[width=0.6\linewidth]{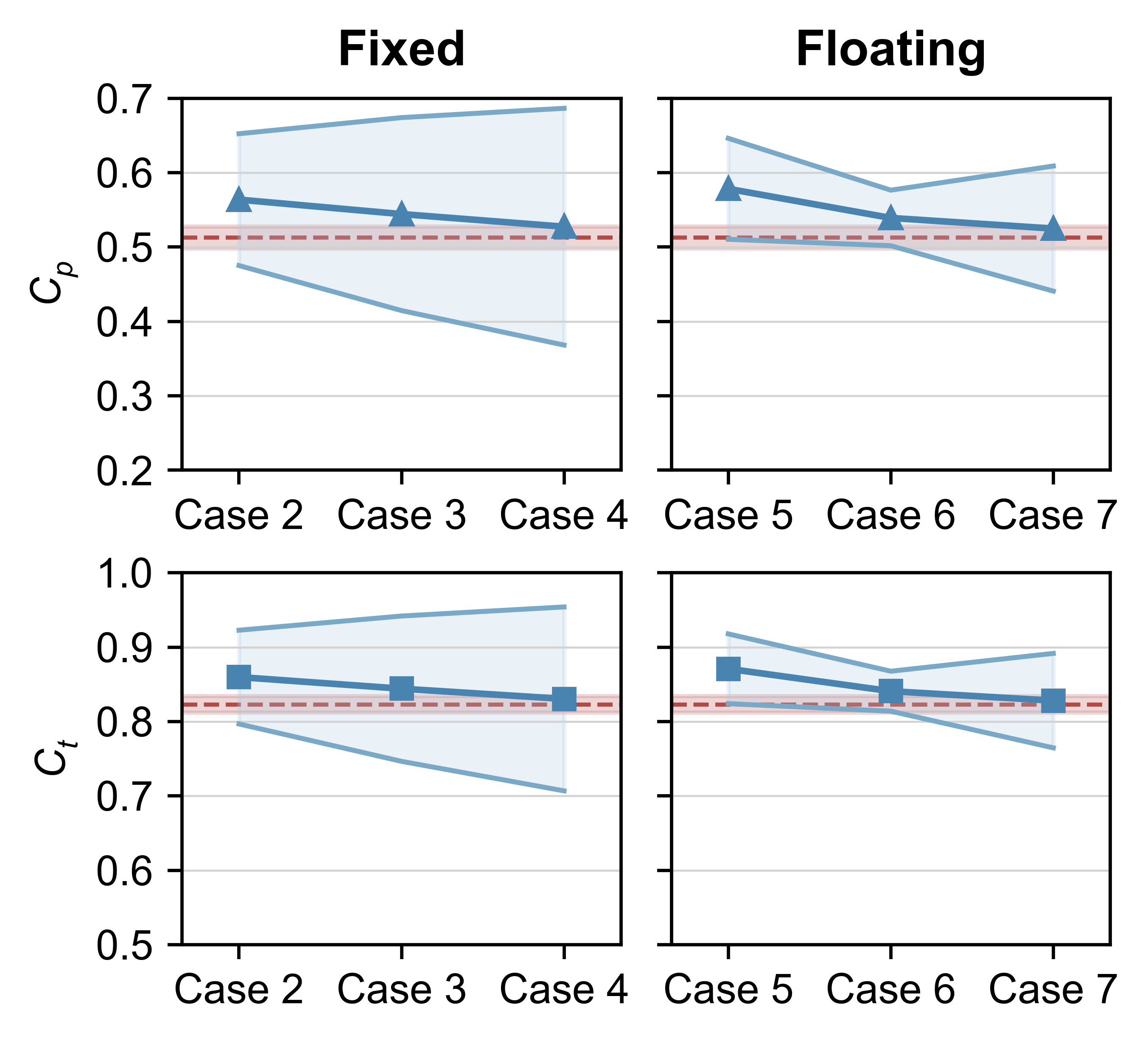}
  \caption{Time-averaged values and two standard deviations ($2\sigma$) of the rotor-level $C_p$ and $C_t$ for wave--current cases. Red lines and shading denote the Case~1 baseline.}\label{fig:performance}
\end{figure}

Figure~\ref{fig:performance} compares the rotor-level turbine performance for Cases~2--7. The introduction of waves slightly increases the time-averaged $C_p$ and $C_t$ relative to the current-only baseline, while platform motion causes only marginal additional changes at the same wave period. Overall, the increments remain below $13$\% for $C_p$ and $6$\% for $C_t$ across all cases. These increases can be partly explained by the nonlinear dependence of turbine loads on inflow velocity. Because instantaneous power scales approximately as $u_{\mathrm{rel}}^3$ and thrust as $u_{\mathrm{rel}}^2$, the time average under an oscillating inflow exceeds the value at the mean velocity (i.e., $\langle u_{\mathrm{rel}}^n \rangle > \langle u_{\mathrm{rel}} \rangle^n$ for $n > 1$).

In contrast to the means, the fluctuations are strongly amplified by waves. The rotor-level $C_p$ fluctuation increases from 0.015 in the current-only baseline (Case~1) to 0.089, 0.130, and 0.159 for the fixed wave--current cases (Cases~2--4), respectively. Surprisingly, for each wave period the floating cases exhibit smaller rotor-level $2\sigma$ values than the corresponding fixed cases despite the additional platform motions. For example, at $T_w = 4.0$ s, the rotor-level $C_p$ fluctuation decreases from 0.130 in the fixed case (Case~3) to 0.037 in the floating case (Case~6). This counterintuitive reduction is examined through spectral analysis in Section~\ref{sec5-2}.

\subsubsection{Blade-Level Contribution}

\begin{figure}[!htbp]
  \centering
  \includegraphics[width=0.6\linewidth]{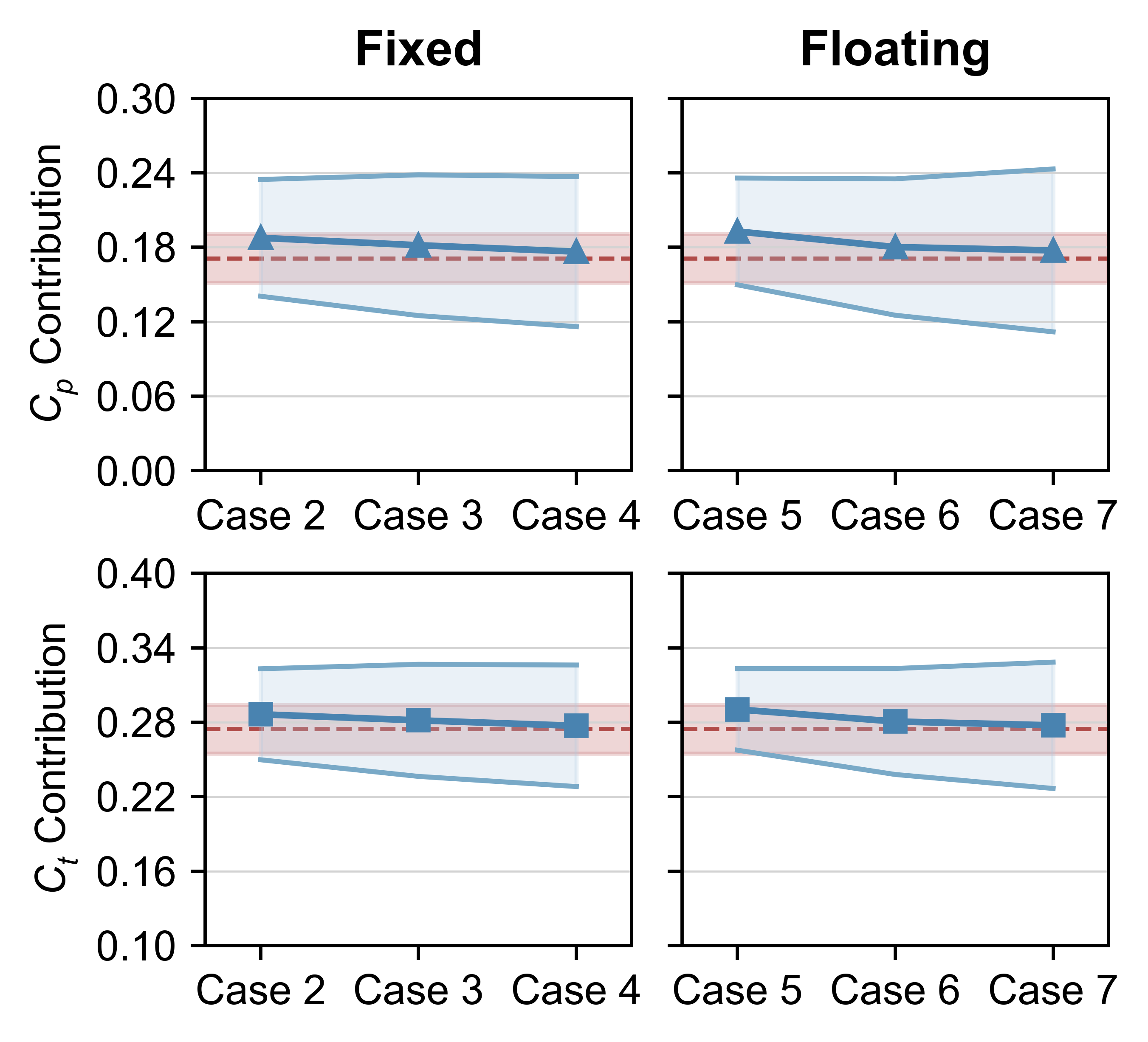}
  \caption{Time-averaged values and two standard deviations ($2\sigma$) of the blade-level contributions to $C_p$ and $C_t$ for wave--current cases. Red lines and shading denote the Case~1 baseline.}\label{fig:element_compare}
\end{figure}

Figure~\ref{fig:element_compare} presents the mean values and two standard deviations of the blade-level contributions to $C_p$ and $C_t$. To ensure a consistent comparison across cases, the analysis tracks a single blade starting from the same azimuthal position in all simulations, with Case~1 again serving as the reference.

In the fixed cases (Cases~2--4), the blade-level values are approximately one-third of the corresponding rotor-level values (Figure~\ref{fig:performance}), reflecting the roughly equal, in-phase contributions of the three blades to the total rotor output. This proportionality suggests that for a fixed platform under wave--current conditions, the rotor-level fluctuation can be well approximated by three times the individual blade fluctuation.

Nevertheless, this proportionality breaks down under floating conditions (Cases~5--7). Although the rotor-level fluctuations decrease from fixed to floating, the blade-level $2\sigma$ remains comparable to the corresponding fixed cases. This contrast implies that the three blades no longer superimpose constructively. The mechanism responsible for this altered superposition is investigated through spectral analysis in Section~\ref{sec5-3}.

\subsection[Spectral Analysis of Cp]{Spectral Analysis of \texorpdfstring{$C_p$}{Cp}} \label{sec5-2}

To identify the dominant frequency components governing the fluctuations in turbine performance, a fast Fourier transform (FFT) analysis is conducted on the equilibrium-state time series of $C_p$, resulting in a frequency resolution of $0.01$ Hz. The current-only baseline is first examined to establish the spectral characteristics under steady inflow, followed by the fixed and floating cases under combined wave--current conditions.

\subsubsection{Current-Only Case}

\begin{figure}[!htbp]
  \centering
  \includegraphics[width=\linewidth]{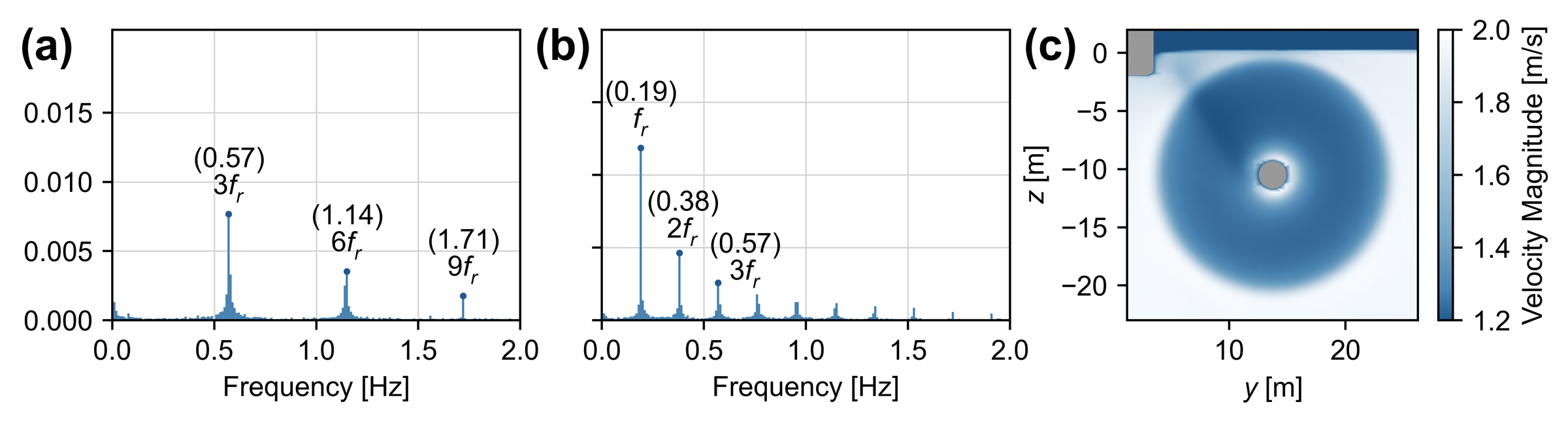}
  \caption{Baseline spectral and flow field characteristics for Case~1: (a) FFT spectrum of rotor-level $C_p$; (b) FFT spectrum of blade-level $C_p$ contribution; (c) time-averaged cross-sectional velocity field showing wing-induced flow disturbances.}\label{fig:turbine_fft_base}
\end{figure}

Figure~\ref{fig:turbine_fft_base}(a) presents the rotor-level $C_p$ spectrum for Case~1. The dominant peaks occur at the blade-passing frequency $3f_r$ and its higher harmonics, where $f_r$ denotes the rotational frequency of the turbine. The physical origin of these peaks can be inferred from the time-averaged cross-sectional flow field shown in Figure~\ref{fig:turbine_fft_base}(c), which reveals a localized velocity deficit of approximately $0.1$ m/s over a $10\degree$ azimuthal extent upstream of the side-wing structure. As each blade traverses this disturbed region once per revolution, the three-blade rotor produces a distinct $3f_r$ signature in the output.

This interpretation is further supported by the blade-level spectrum shown in Figure~\ref{fig:turbine_fft_base}(b). For an individual blade, spectral peaks appear at the rotational frequency $f_r$ and its harmonics ($2f_r$, $3f_r$, $\ldots$), with the fundamental component corresponding to the periodic encounter with the wing-disturbed flow once per revolution. The contrast between the blade- and rotor-level spectra arises from phase cancellation among the three blades. The contribution of blade $k$ ($k = 0, 1, 2$) at the $n$-th harmonic of $f_r$ is assumed to be:
\begin{equation}
    C_{p,k}^{(n)}(t) = A_{k}^{(n)} \cos\left(2\pi n f_r t + \phi_{r,k}^{(n)} \right),
\end{equation}
where $A_k^{(n)}$ and $\phi_{r,k}^{(n)}$ denote the amplitude and phase offset of the $n$-th harmonic, respectively. Owing to the $120\degree$ azimuthal spacing, $\phi_{r,k}^{(n)}$ satisfies the following relationship:
\begin{equation}
    \phi_{r,k}^{(n)} = \phi_{r,0}^{(n)} + \frac{2\pi n k}{3}.
\end{equation}
For approximately equal blade amplitudes, as expected for the symmetric rotor, the corresponding rotor-level contribution contains the following blade phase factor:
\begin{equation}
    \sum_{k=0}^{2}\exp\left(-\mathrm{i}\frac{2\pi n k}{3}\right)
    =
    \begin{cases}
    3, & n \equiv 0\pmod{3} \\
    0, & \text{otherwise}
    \end{cases}.
    \label{eq:phase_factor}
\end{equation}
Consequently, only the harmonics where $n = 3, 6, 9, \ldots$ survive the rotor-level summation, whereas the $f_r$ and $2f_r$ components cancel out. This phase-cancellation mechanism provides a critical reference for interpreting the spectral behavior under combined wave--current conditions.

\subsubsection{Wave--Current Cases}

\begin{figure}[!htbp]
  \centering
  \includegraphics[width=\linewidth]{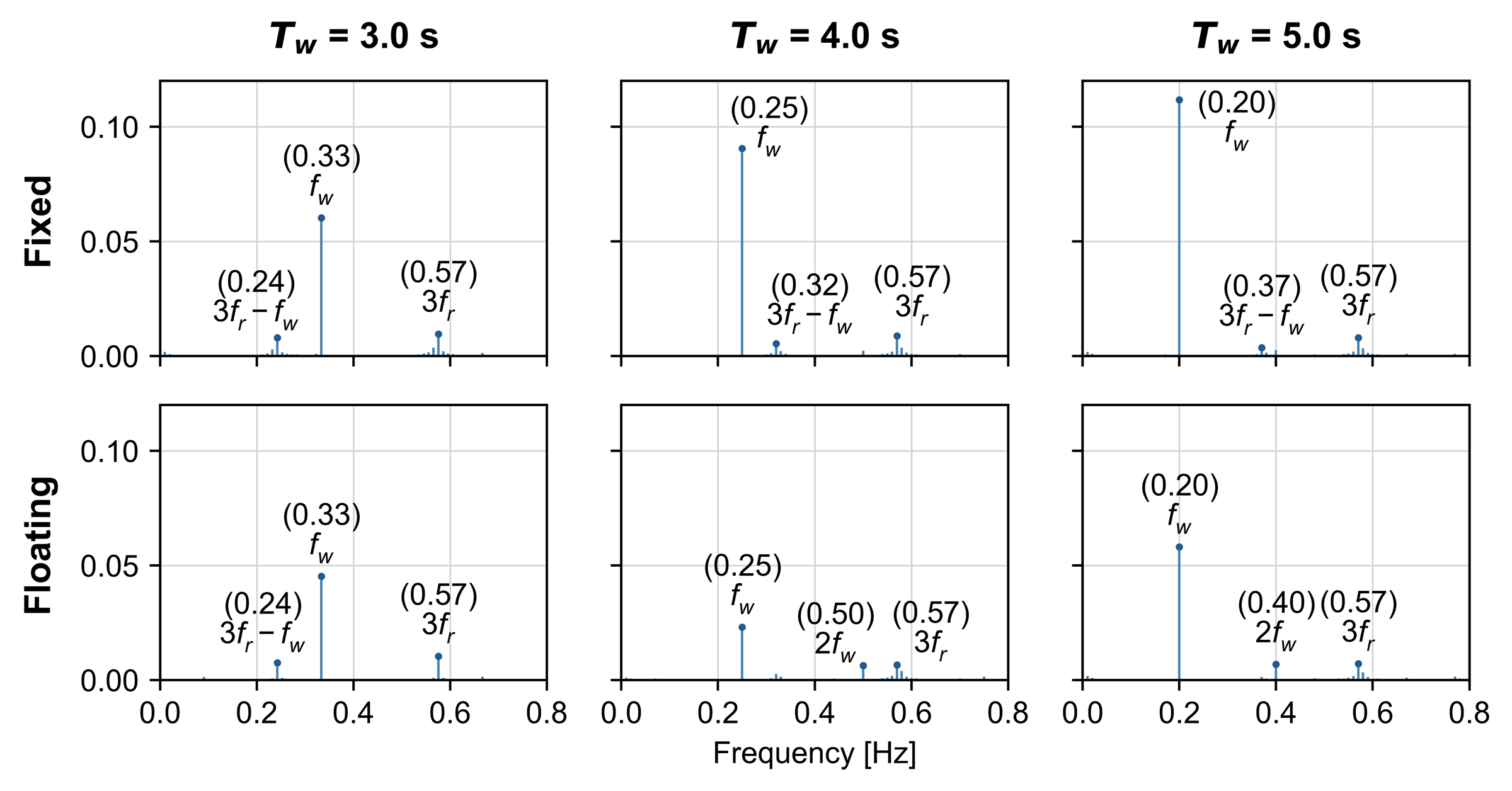}
  \caption{FFT spectra of rotor-level $C_p$ for wave--current cases with spectral peaks annotated.}\label{fig:turbine_fft}
\end{figure}

Figure~\ref{fig:turbine_fft} presents the rotor-level $C_p$ spectra for Cases~2--7. In the fixed cases, the $f_w$ component emerges as the dominant spectral component, reflecting the direct wave-induced loading at the incident wave frequency. Additional peaks at $3f_r - f_w$ and $3f_r$ are also observed, but their amplitudes remain substantially smaller. In the floating cases, the overall spectral structure remains qualitatively similar. However, the amplitude of the $f_w$ peak is notably reduced across all wave periods. This attenuation of the $f_w$ component directly explains the mitigated rotor-level fluctuations observed in the time-domain comparison (Figure~\ref{fig:performance}).

\begin{figure}[!htbp]
  \centering
  \includegraphics[width=\linewidth]{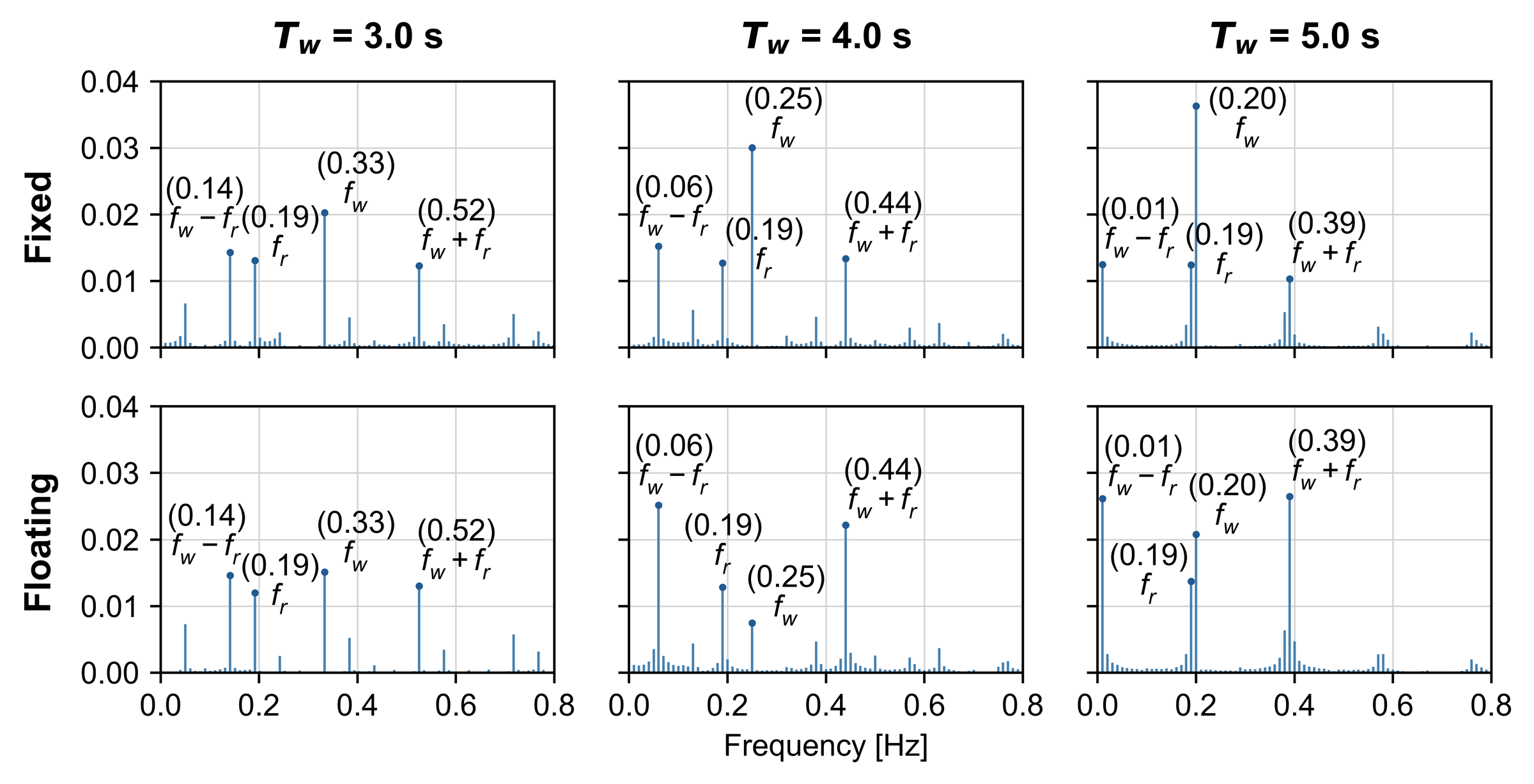}
  \caption{FFT spectra of the blade-level $C_p$ contribution for wave--current cases with spectral peaks annotated.}\label{fig:element_fft}
\end{figure}

Figure~\ref{fig:element_fft} extends the spectral analysis to the single-blade level, where each case exhibits four dominant frequencies: the wave frequency $f_w$, rotation frequency $f_r$, and the sum- and difference-frequency sidebands $f_w \pm f_r$, consistent with the rotational sampling of waves documented by \citet{Draycott2020}. Comparing the fixed and floating cases reveals a clear spectral redistribution. Although the peak frequencies remain identical, the amplitude at $f_w$ decreases and the amplitudes at $f_w \pm f_r$ increase in floating cases. Moreover, the reduction in the $f_w$ component is most pronounced under the mid-period condition (Case~6). When the three blade signals are summed to the rotor level, the $f_w$ components persist, whereas the $f_w \pm f_r$ components are strongly attenuated (Figure~\ref{fig:turbine_fft}).

\subsection{Physical Mechanism} \label{sec5-3}

To clarify the underlying physical mechanism, the spectral redistribution is interpreted using the relative streamwise velocity experienced by the rotating blades. The contribution of blade $k$ can be expressed as the summation of the power generated by actuator elements:
\begin{equation}
    \begin{aligned}
        C_{p,k}(t) &= \sum_r \mathcal{F}_{r}\left[u_{\mathrm{sample}}(r,t)\right] \\
        &\approx \sum_r \left\{ \mathcal{F}_{r}\left[u_0\right]
        + \mathcal{F}'_{r}\left[u_0\right] \Delta u_{\mathrm{sample}}(r,t) \right\}
    \end{aligned}.
\end{equation}
Here, $u_{\mathrm{sample}}$ denotes the externally induced streamwise velocity sampled by the actuator element at radial position $r$, excluding local turbine-induced feedback. $\mathcal{F}_{r}$ maps it to the instantaneous local $C_p$ contribution. The effects of local turbine-induced velocity and blade rotational velocity are implicitly contained within this mapping. Because the external perturbations are small relative to the mean inflow, the local response is assumed to vary approximately linearly with the sampled velocity perturbation, $\Delta u_{\mathrm{sample}}$. Spanwise aggregation changes spectral amplitudes but introduces no new frequency components. Therefore, the element-level components derived below are inherited at the blade level.

\begin{figure}[!htbp]
  \centering
  \includegraphics[width=0.6\linewidth]{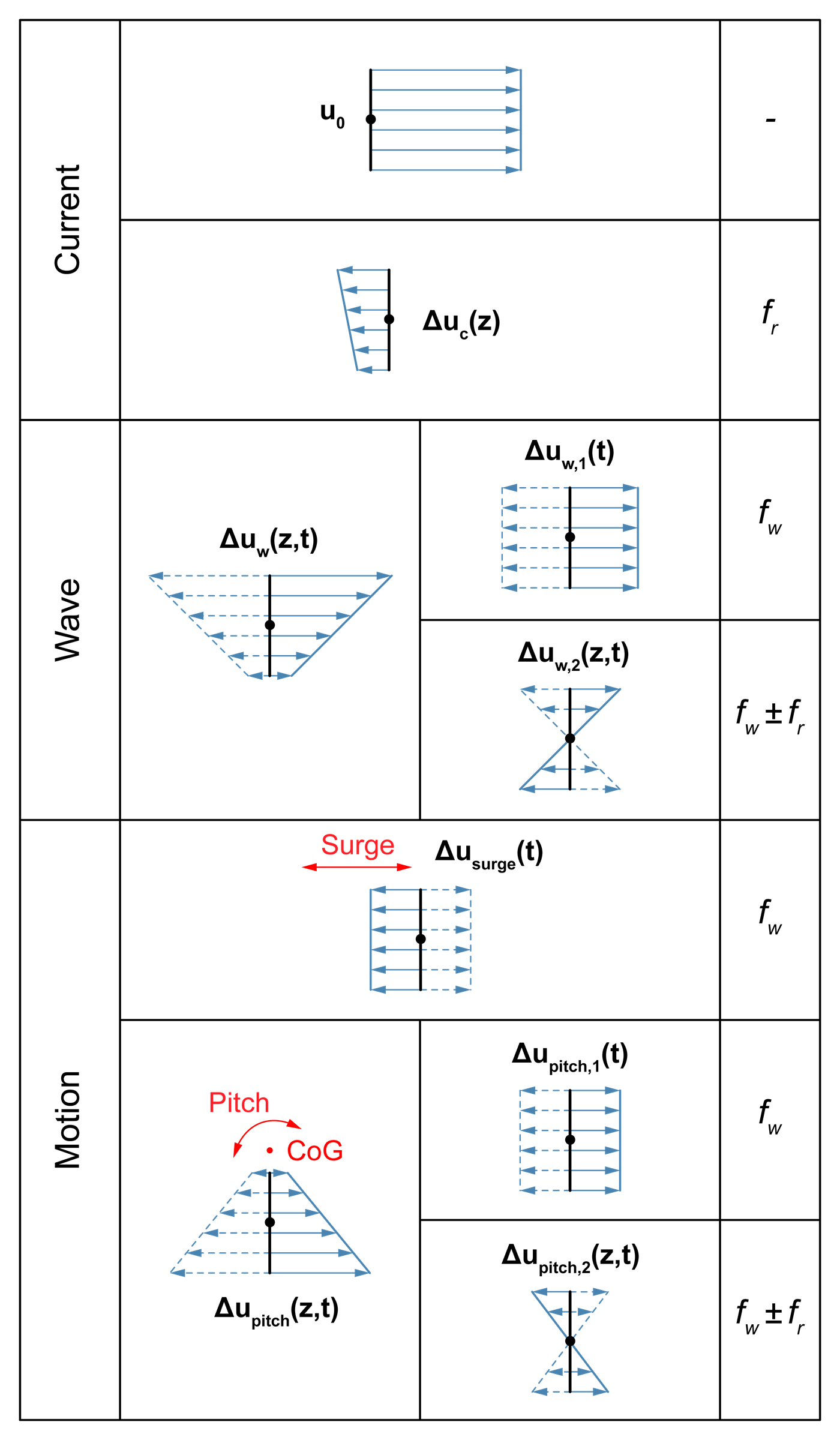}
  \caption{Schematic illustration of blade-sampled streamwise relative-velocity components underlying the spectral redistribution in floating cases.}
  \label{fig:mechanism}
\end{figure}

Under this approximation, the dominant spectral components can be inferred from those of $\Delta u_{\mathrm{sample}}$, which can be further decomposed as:
\begin{equation}
    \Delta u_{\mathrm{sample}} = \Delta u_c + \Delta u_w + (\Delta u_{\mathrm{surge}} + \Delta u_{\mathrm{pitch}}),
    \label{eq:u_decomposition}
\end{equation}
where $\Delta u_c$ is the spatially non-uniform steady inflow, $\Delta u_w$ is the wave-induced orbital velocity, and $\Delta u_{\mathrm{surge}}$ and $\Delta u_{\mathrm{pitch}}$ are the velocity contributions associated with platform surge and pitch. Heave is excluded from this streamwise decomposition because its vertical velocity acts perpendicular to the axial inflow. Figure~\ref{fig:mechanism} schematically illustrates these velocity components.

This decomposition provides a framework for understanding the physical origins of the frequency redistribution. For instance, the component at $f_r$ arises as the rotating actuator elements sample $\Delta u_c$, as discussed in Section~\ref{sec5-2}. The contributions of $\Delta u_w$ and $(\Delta u_{\mathrm{surge}}+\Delta u_{\mathrm{pitch}})$ are therefore discussed separately below.

\subsubsection{Wave-Induced Contribution}

The fixed cases incorporate only the wave-induced velocity, thereby isolating its specific contribution. The incident wave introduces a temporal oscillation at $f_w$, and its orbital velocity also varies spatially over the rotor-swept area. For simplicity, this spatial variation is approximated as linear, so the wave-induced velocity can be written as:
\begin{equation}
    \Delta u_w(z,t) = u_w \left[1+c_w(z-z_{\mathrm{hub}})\right]\sin(2\pi f_w t+\phi_w),
    \label{eq:u_wave_component_0}
\end{equation}
where $u_w$ denotes the wave-induced velocity amplitude at the hub position $z_{\mathrm{hub}}$, $c_w$ characterizes the vertical gradient of the wave velocity, and $\phi_w$ is the phase of the wave-induced velocity. This velocity field is periodically sampled at $f_r$ by the rotating blades.

Furthermore, the vertical coordinate of the actuator element is:
\begin{equation}
    z_k(r,t) = z_{\mathrm{hub}} + r\sin(2\pi f_r t+\phi_{r,k}),
    \label{eq:blade_position}
\end{equation}
where $\phi_{r,k}$ is the azimuthal phase of blade $k$ ($k = 0, 1, 2$), with $\phi_{r,k} = \phi_{r,0} + 2\pi k/3$ for a three-bladed rotor. Substituting $z_k$ into Eq.~\eqref{eq:u_wave_component_0} gives the time-varying velocity experienced by this sampling element:
\begin{equation}
    \begin{split}
        \Delta u_{w}(r,t)
        &=u_w \left[1+ c_w r \sin(2\pi f_r t+\phi_{r,k})\right]\sin(2\pi f_w t+\phi_w)
        \\
        &=
        \underbrace{u_w\sin(2\pi f_w t+\phi_w)}_{\Delta u_{w,1}} +
        \underbrace{u_w c_w r \sin(2\pi f_r t+\phi_{r,k}) \sin(2\pi f_w t+\phi_w)}_{\Delta u_{w,2}}
    \end{split},
    \label{eq:u_wave_component}
\end{equation}
where $\Delta u_{w,1}$ is independent of blade azimuthal position, thus contributing to the pure wave-frequency component at $f_w$, whereas the term $\Delta u_{w,2}$ produces sideband components at $f_w \pm f_r$. Accordingly, the amplitude of the $f_w$ component is expected to scale mainly with the hub-level wave velocity amplitude $u_w$, while the sideband amplitudes scale with $u_w c_w$ and therefore also depend on the vertical velocity gradient. This interpretation is consistent with the observations: as the wave period increases, $u_w$ increases, making the $f_w$ peak in Figure~\ref{fig:element_fft} more pronounced. Meanwhile, the reduction in $c_w$ partially offsets this increase, resulting in relatively small variations in the sideband amplitudes for the fixed cases.

\subsubsection{Motion-Induced Contribution}

The floating cases introduce additional motion-induced relative velocities, with surge and pitch providing the dominant streamwise contributions. Surge induces an approximately uniform perturbation over the rotor disk, thereby primarily affecting the $f_w$ component:
\begin{equation}
    \Delta u_{\mathrm{surge}}(t) = - v_x \sin(2\pi f_w t+\phi_{\mathrm{surge}}),
    \label{eq:u_surge_component}
\end{equation}
where $v_x$ and $\phi_{\mathrm{surge}}$ denote the amplitude and phase of the wave-frequency surge velocity, respectively. The negative sign arises from the definition of relative velocity in Eq.~\eqref{eq:coupled}. Pitch angular velocity, by contrast, produces a position-dependent velocity perturbation:
\begin{equation}
    \Delta u_{\mathrm{pitch}}(z,t) = - \omega_y (z-z_c) \sin(2\pi f_w t+\phi_{\mathrm{pitch}}),
    \label{eq:u_pitch_component_0}
\end{equation}
where $\omega_y$ and $\phi_{\mathrm{pitch}}$ denote the amplitude and phase of the pitch angular velocity, respectively; $z_c$ denotes the vertical position of the platform center of gravity. Similarly, the pitch-induced change in relative velocity is obtained by substituting Eq.~\eqref{eq:blade_position} into Eq.~\eqref{eq:u_pitch_component_0}:
\begin{equation}
    \begin{split}
        \Delta u_{\mathrm{pitch}}(r,t) & = - \omega_y [ z_{\mathrm{hub}} + r\sin(2\pi f_r t+\phi_{r,k}) - z_c ] \sin(2\pi f_w t+\phi_{\mathrm{pitch}})
        \\
        & = \underbrace{\omega_y ( z_c - z_{\mathrm{hub}} ) \sin(2\pi f_w t+\phi_{\mathrm{pitch}})}_{\Delta u_{\mathrm{pitch},1}}
        \\
        &\quad
        \underbrace{- \omega_y r \sin(2\pi f_r t+\phi_{r,k}) \sin(2\pi f_w t+\phi_{\mathrm{pitch}})}_{\Delta u_{\mathrm{pitch},2}}
    \end{split},
    \label{eq:u_pitch_component}
\end{equation}
which can also be decomposed into a $f_w$ component and $f_w \pm f_r$ sidebands. The first term $\Delta u_{\mathrm{pitch},1}$ represents the pitch-induced velocity at the turbine hub and contributes to the $f_w$ component, whereas the second term $\Delta u_{\mathrm{pitch},2}$ reflects the spatial variation across the rotor caused by platform pitch and produces sideband components at $f_w \pm f_r$.

Combining Eqs.~\eqref{eq:u_wave_component},~\eqref{eq:u_surge_component} and \eqref{eq:u_pitch_component}, the relative velocity perturbation in floating cases can be grouped into $f_r$, $f_w$ and $f_w \pm f_r$ components:
\begin{equation}
    \Delta u_{\mathrm{sample}} =
    \underbrace{\Delta u_c}_{f_r\ \mathrm{component}} +
    \underbrace{\left(\Delta u_{w,1}+\Delta u_{\mathrm{surge}}+\Delta u_{\mathrm{pitch},1}\right)}_{f_w\ \mathrm{component}}
    + \underbrace{\left(\Delta u_{w,2}+\Delta u_{\mathrm{pitch},2}\right)}_{f_w\pm f_r\ \mathrm{components}}.
    \label{eq:floating_grouped}
\end{equation}
This decomposition explicitly elucidates the physical origins of the different spectral components, providing the basis for quantifying the spectral redistribution from fixed to floating cases.

\subsubsection{Blade-Level Spectral Redistribution}

Based on Eq.~\eqref{eq:floating_grouped}, the element-level $f_w$ component can be evaluated by treating the wave- and motion-induced velocities as complex amplitudes:
\begin{equation}
    \begin{split}
    \left|A_{f_w}^{\mathrm{floating}}\right|
    &= \left|u_w\exp(\mathrm{i}\phi_w)
    - v_x\exp(\mathrm{i}\phi_{\mathrm{surge}})
    + \omega_y(z_c-z_{\mathrm{hub}})\exp(\mathrm{i}\phi_{\mathrm{pitch}})\right|
    \\
    &= \left|u_w
    - v_x\exp[\mathrm{i}(\phi_{\mathrm{surge}}-\phi_w)]
    + \omega_y(z_c-z_{\mathrm{hub}})\exp[\mathrm{i}(\phi_{\mathrm{pitch}}-\phi_w)]\right|
    \end{split}.
    \label{eq:fw_complex_amplitude}
\end{equation}
Since this expression is independent of the radial position $r$, it also represents the blade-level $f_w$ amplitude after spanwise aggregation. Table~\ref{tab:motion_wave_phase} summarizes the relevant velocity amplitudes and phase differences extracted from FFTs of the platform motion and wave velocity time series. Here, $u_w$ and $\phi_w$ are extracted at hub depth from the empty-tank wave--current simulations at $x = 0$ m and phase-shifted via the simulated wavelength $\lambda_w$ to the equilibrium rotor station. Across all floating cases, the surge velocity remains broadly in phase with the wave-induced velocity ($|\phi_{\mathrm{surge}}-\phi_w| < 90\degree$), whereas the pitch response is nearly out of phase ($|\phi_{\mathrm{pitch}}-\phi_w| > 90\degree$). Consequently, both surge and pitch motions tend to compensate for the wave-induced $f_w$ component.

\begin{table}[!htbp]
\centering
\caption{Wave-frequency velocity amplitudes and phase differences of platform motions relative to the wave-induced velocity at the rotor location.}\label{tab:motion_wave_phase}
\begin{tabular}{lrrrrr}
\hline
\multirow{2}{*}{Case}
& \multicolumn{2}{c}{Phase difference}
& \multicolumn{3}{c}{Amplitude at $f_w$} \\
\cline{2-3}\cline{4-6}
& $\phi_{\mathrm{surge}} - \phi_w$ [\degree] & $\phi_{\mathrm{pitch}} - \phi_w$ [\degree]
& $u_w$ [m/s] & $v_x$ [m/s] & $\omega_y$ [rad/s] \\
\hline
5 & -48.8 & -143.6 & 0.050 & 0.040 & $<0.001$ \\
6 & -57.6 & -148.8 & 0.112 & 0.051 & 0.014  \\
7 & -7.7  &  173.9 & 0.162 & 0.094 & 0.019  \\
\hline
\end{tabular}
\end{table}

For the fixed cases, the corresponding reference amplitude is simply $\left|A_{f_w}^{\mathrm{fixed}}\right| = u_w$. The effectiveness of the motion-induced compensation can therefore be quantified by the amplitude ratio $\left|A_{f_w}^{\mathrm{floating}}/A_{f_w}^{\mathrm{fixed}}\right|$. In Case~5, the wave-induced velocity amplitude is $u_w = 0.050$ m/s and the surge-induced velocity amplitude reaches $v_x = 0.040$ m/s. The pitch contribution is negligible, so the compensation is dominated by surge and remains incomplete because of the phase difference $\phi_{\mathrm{surge}}-\phi_w = -48.8\degree$:
\begin{equation}
    \left|A_{f_w}^{\mathrm{floating}}/A_{f_w}^{\mathrm{fixed}}\right| \approx 0.755.
\end{equation}
In Case~6, the wave-induced velocity amplitude increases to $u_w = 0.112$ m/s, while the surge- and hub-level pitch-induced velocity amplitudes reach $v_x = 0.051$ m/s and $\omega_y(z_c-z_{\mathrm{hub}}) \approx 0.105$ m/s, respectively. Their combined effect produces the strongest cancellation of the $f_w$ component:
\begin{equation}
    \left|A_{f_w}^{\mathrm{floating}}/A_{f_w}^{\mathrm{fixed}}\right| \approx 0.136.
\end{equation}
In Case~7, the wave- and motion-induced velocity amplitudes increase further to $u_w = 0.162$ m/s, $v_x = 0.094$ m/s, and $\omega_y(z_c-z_{\mathrm{hub}}) \approx 0.143$ m/s. However, the motion-induced contribution becomes excessive, resulting in overcompensation and weaker attenuation:
\begin{equation}
    \left|A_{f_w}^{\mathrm{floating}}/A_{f_w}^{\mathrm{fixed}}\right| \approx 0.469.
\end{equation}

Overall, the attenuation of the blade-level $f_w$ fluctuation is governed by the balance between the amplitudes and phase relationships of the wave- and motion-induced velocity components. The strongest attenuation occurs in Case~6, where the two components are most closely balanced. In contrast, Case~5 is dominated by the wave-induced velocity, whereas Case~7 is dominated by the motion-induced velocity, resulting in only partial attenuation in both cases. This interpretation is consistent with the variation of the $f_w$ component observed in Section~\ref{sec5-2}.

The $f_w \pm f_r$ sideband components follow a different trend. From Eqs.~\eqref{eq:u_wave_component} and \eqref{eq:u_pitch_component}, the corresponding element-level amplitude can be written as:
\begin{equation}
    \left|A_{f_w\pm f_r}^{\mathrm{floating}}\right|
    = \frac{r}{2}\left|u_w c_w
    - \omega_y \exp[\mathrm{i}(\phi_{\mathrm{pitch}}-\phi_w)]\right|.
\end{equation}
In the floating cases, $\phi_{\mathrm{pitch}}-\phi_w$ is close to $180\degree$, meaning that the pitch-induced term constructively reinforces the wave-induced contribution. Consequently, the spatially varying pitch-induced velocity amplifies the sideband components at every actuator element, which, after spanwise aggregation, also leads to enhanced blade-level $f_w \pm f_r$ components once the pitch motion becomes appreciable.

\subsubsection{Rotor-Level Spectral Redistribution}

When the resulting blade-level spectral components are summed at the rotor level, the spectral characteristics at $f_w$ are preserved because the wave-induced velocities experienced by the three blades share nearly identical $\phi_w$. However, the sideband components are strongly attenuated, which can be explained by the phase-cancellation mechanism introduced in Section~\ref{sec5-2}. A sideband signal derives from the product of a wave-frequency component and a rotation-frequency component:
\begin{equation}
    \begin{aligned}
    &\sin(2\pi f_w t + \phi_w)
    \sin(2\pi f_r t + \phi_{r,k}) \\
    &\quad =
    \frac{1}{2}\Big[
    \cos\left(2\pi(f_w - f_r)t + \phi_w - \phi_{r,k}\right) 
    - \cos\left(2\pi(f_w + f_r)t + \phi_w + \phi_{r,k}\right)
    \Big]
    \end{aligned}.
\end{equation}
The two terms correspond to the difference- and sum-frequency sidebands, respectively. Here, the rotation phase $\phi_{r,k}$ carries the blade-dependent offsets imposed by the $120\degree$ azimuthal spacing. Therefore, when the three blade-level sideband signals are summed, $\phi_w$ does not affect the cancellation, while $\phi_{r,k}$ follows the same summation rule described by Eq.~\eqref{eq:phase_factor}. Consequently, the $f_w \pm f_r$ components are significantly attenuated at the rotor level, even though they remain visible at the blade level.

\section{Conclusions} \label{sec6}

This study develops a fully coupled CFD framework within OpenFOAM to investigate the hydrodynamic response and power conversion performance of a dual-rotor floating horizontal-axis tidal turbine (FHATT) under combined wave--current conditions. The results show that the floating platform reaches dynamic equilibrium, with its dominant motions occurring at the incident wave frequency. Turbine loads act primarily as feedback rather than excitation sources in heave and pitch and provide effective pitch damping, particularly when the wave period approaches the platform natural period. While wave loading slightly affects the mean power and thrust coefficients, it substantially increases turbine performance fluctuations. Compared with the corresponding fixed cases, floating operation reduces rotor-level fluctuations while maintaining comparable blade-level fluctuations. This reduction is attributed to a spectral redistribution mechanism. Platform motion partially compensates for the wave-induced velocity perturbation at $f_w$, whereas pitch motion enhances the blade-level $f_w \pm f_r$ sidebands. These sidebands are largely cancelled at the rotor level because of the inter-blade phase differences. Overall, these findings demonstrate the importance of fully coupled CFD simulations for capturing motion--load feedback mechanisms that cannot be accurately represented by prescribed-motion approaches or geometry-simplified models.

However, the present study assumes a prescribed rotor speed to isolate the hydrodynamic effects, corresponding to a high-frequency limit in which the wave periods are shorter than the typical response time of the turbine control system. Under realistic operating conditions, variable-speed control would introduce additional feedback among the inflow velocity, rotor speed, generator torque, and turbine loading, potentially altering both the platform dynamics and turbine performance. Future work will therefore incorporate turbine control dynamics into the fully coupled CFD framework to establish a more comprehensive model and evaluate the influence of control strategies on power fluctuations, structural loading, and platform response.

\section*{Acknowledgments}
This research is supported by the ``Intergovernmental International Science and Technology Innovation Cooperation'' (Grant number 2024YFE0101200) funded by Ministry of Science and Technology, Department of International Cooperation.

\appendix

\section{Free Decay Tests}
\label{app:free-decay-period}
\setcounter{figure}{0}
\setcounter{table}{0}

\begin{figure}[!htbp]
\centering
\includegraphics[width=\linewidth]{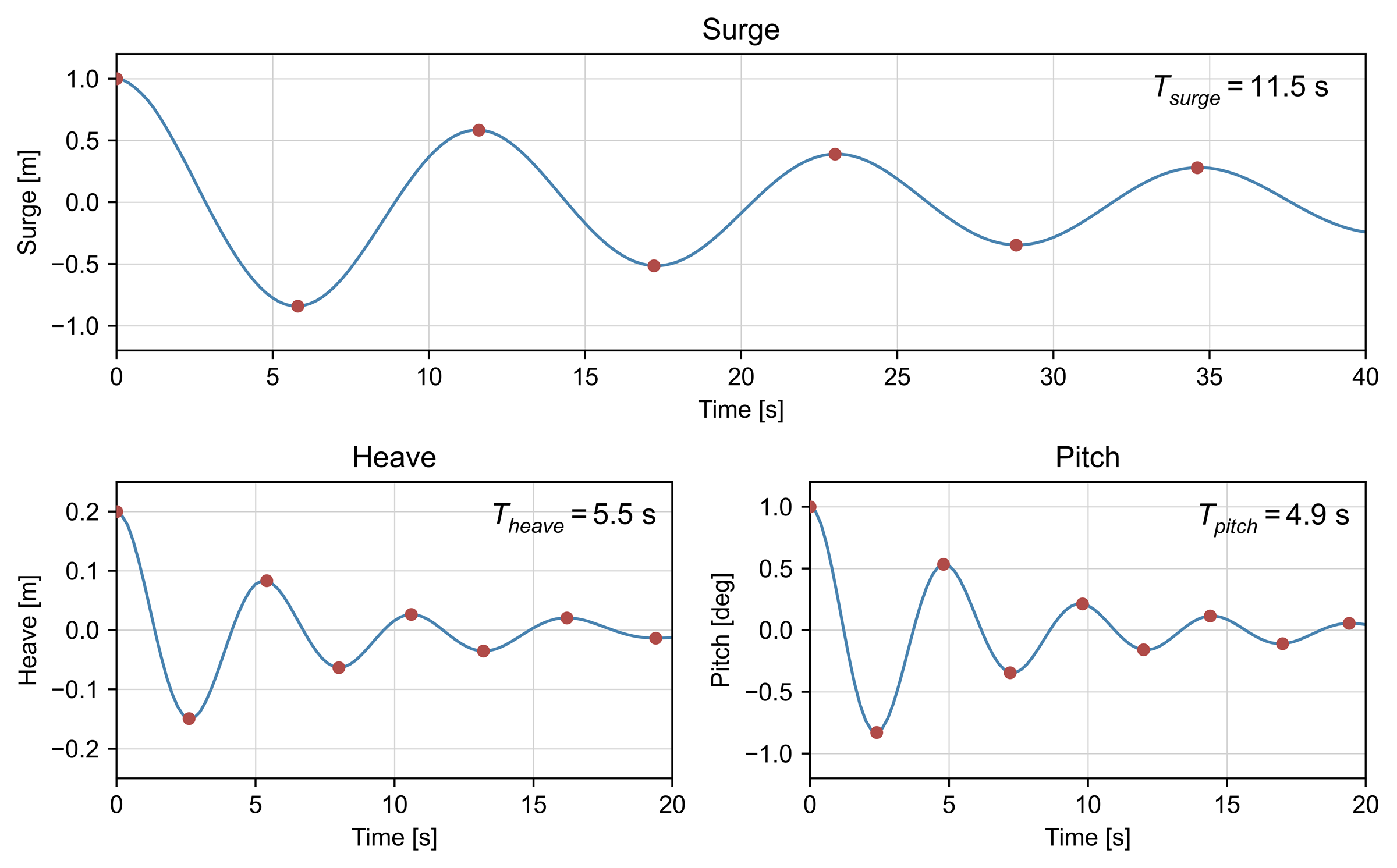}
\caption{Time histories of free decay and natural periods for the coupled system in surge, heave, and pitch.}
\label{fig:free_decay_period}
\end{figure}

Free decay simulations were conducted in still water without rotor forcing to determine the natural periods of the moored platform in surge, heave, and pitch. Each degree of freedom was released independently from a small initial displacement or rotation with all other coordinates restrained, and the corresponding damped period was extracted by averaging the peak-to-peak intervals of the decay response. The resulting time histories are presented in Figure~\ref{fig:free_decay_period}.

The extracted constrained periods are $T_{\mathrm{surge}} = 11.5$ s, $T_{\mathrm{heave}} = 5.5$ s, and $T_{\mathrm{pitch}} = 4.9$ s. The substantially longer surge period reflects the relatively compliant horizontal restoring stiffness of the catenary mooring system, whereas heave and pitch are governed mainly by stronger hydrostatic restoring. For a $55$ m platform with a mass of $850$ t and an operational draft of $2.0$ m, periods of several seconds in heave and pitch, together with a longer mooring-controlled surge mode, are physically reasonable.

\section{Numerical Validation and Grid Independence Study}
\label{app:numerical-validation}
\setcounter{figure}{0}
\setcounter{table}{0}

\subsection*{Wave--Current Field Validation}
\label{app:wave-validation}

This section assesses whether the stationary background mesh resolves wave--current propagation accurately throughout the computational domain. The theoretical wavelength is determined from the wave--current dispersion relation:
\begin{equation}
(\omega - k u_0)^2 = g k \tanh(k h),
\label{eq:dispersion-current}
\end{equation}
where $\omega = 2\pi / T_w$ is the angular frequency and $k = 2\pi / \lambda_w$ is the wave number.

\begin{figure}[!htbp]
    \centering
    \includegraphics[width=\linewidth]{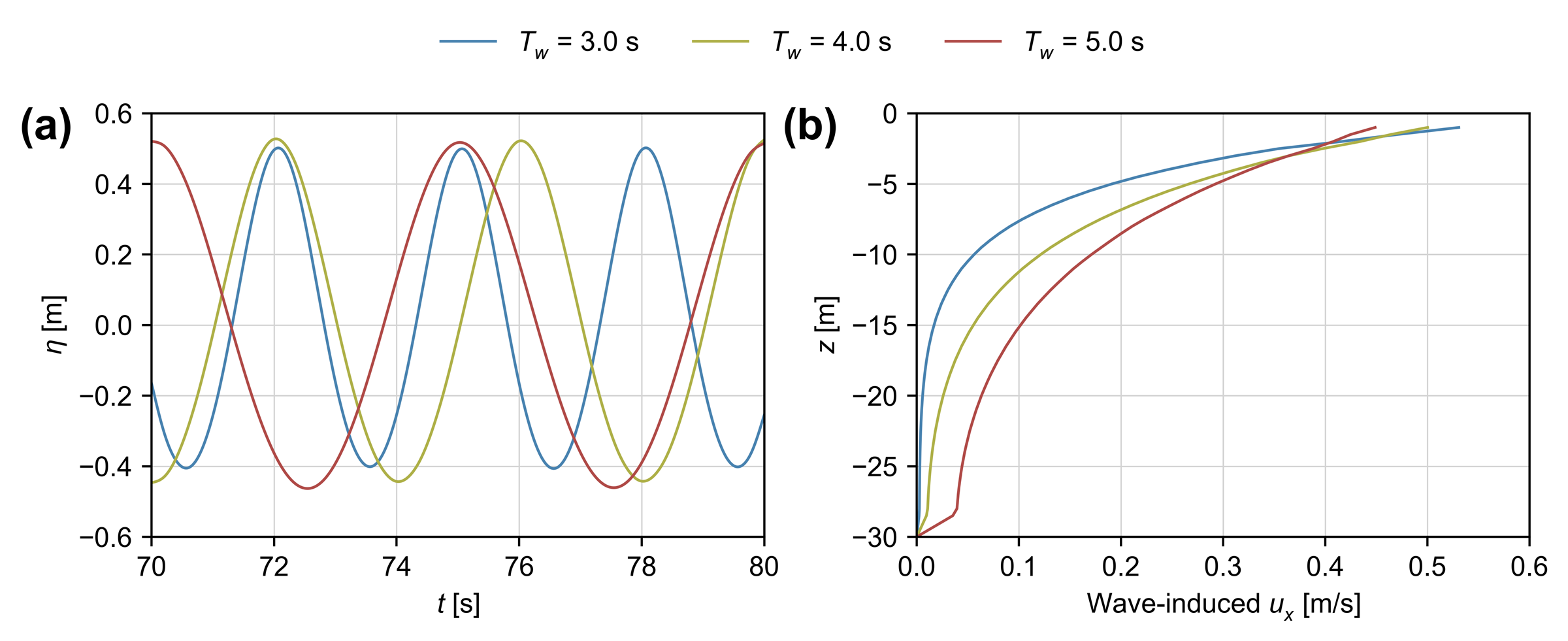}
    \caption{Verification of the wave--current environment: (a) free-surface elevation time series over $70$--$80$ s; (b) wave-induced streamwise velocity amplitudes over the water depth.}\label{fig:wave_verify}
\end{figure}

The background mesh is validated by simulating an undisturbed wave--current field generated using the streamFunction method. Figure~\ref{fig:wave_verify}(a) presents the free-surface elevation time histories at the domain center during the steady-state period. Only the $T_w = 3.0$ s case exhibits a slight reduction in wave height because of its relatively short wavelength. As summarized in Table~\ref{tab:wavelength-verification}, the simulated wavelengths agree closely with the theoretical predictions, with relative errors below $0.3$\%. In addition, Figure~\ref{fig:wave_verify}(b) shows that the penetration depth of the wave-induced streamwise velocity amplitude increases with wave period, consistent with wave theory. Overall, these results demonstrate that the adopted mesh accurately reproduces the prescribed wave--current field.

\begin{table}[!htbp]
\centering
\caption{Verification of wavelengths in the wave--current simulations.}\label{tab:wavelength-verification}
\begin{tabular}{cccc}
    \hline
    $T_w$ [s] & Theoretical $\lambda_w$ [m] & Simulated $\lambda_w$ [m] & Error [\%] \\
    \hline
    3.0 & 24.59 & 24.54 & 0.19 \\
    4.0 & 39.35 & 39.24 & 0.28 \\
    5.0 & 57.18 & 57.25 & 0.13 \\
    \hline
\end{tabular}
\end{table}

\subsection*{ALM Validation}
\label{app:alm-validation}

The ALM is validated against the experimental measurements of \citet{RN26} for a single-rotor tidal turbine with a rotor diameter of $D = 0.8$ m, tested in a cavitation tunnel. Owing to blockage effects introduced by the confined tunnel cross-section, the original study applied a blockage correction based on actuator disc theory. To ensure a consistent comparison with the present simulations, the inverse correction is applied here to the experimental $C_p$ and $C_t$ data.

\begin{figure}[!htbp]
    \centering
    \includegraphics[width=\linewidth]{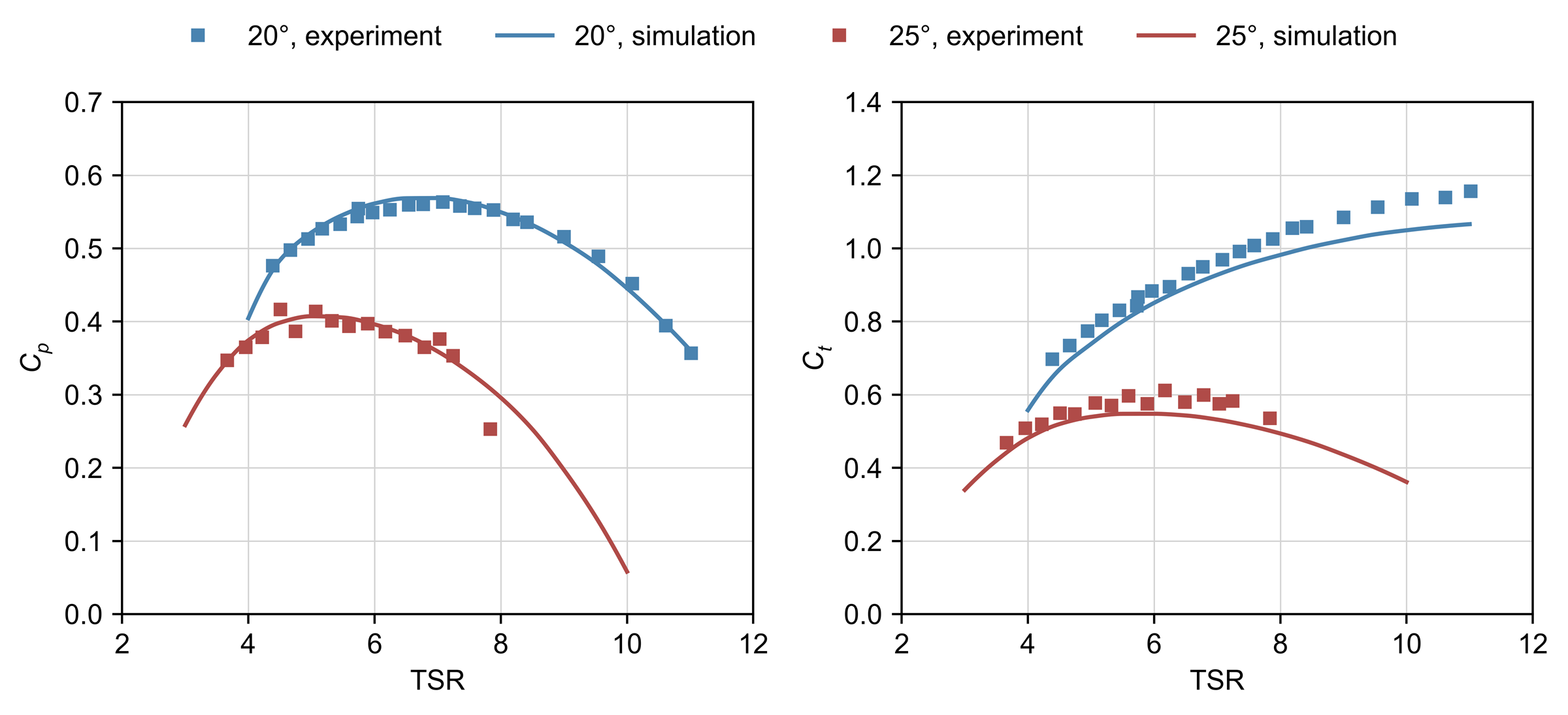}
    \caption{Comparison of experimental and simulated power and thrust coefficients at blade pitch angles of $20\degree$ and $25\degree$.}
    \label{fig:verification}
\end{figure}

A three-dimensional computational domain matching the tunnel geometry is constructed to replicate the experimental setup. The turbine blades are represented using the ALM with the same blade geometry and a minimum mesh resolution of $R/24$. The lift and drag coefficients are obtained from XFOIL at $\mathrm{Re} = 2.0 \times 10^5$, consistent with the experimental operating conditions. Figure~\ref{fig:verification} compares the predicted and measured $C_p$ and $C_t$ over a range of $\mathrm{TSR}$ values for blade pitch angles of $20\degree$ and $25\degree$. The ALM accurately reproduces the experimental trends, although $C_t$ is slightly underpredicted. Nevertheless, at the design pitch angle of $20\degree$ adopted in the present study, relative errors near $\mathrm{TSR} = 6.0$ remain below $4$\% for both $C_p$ ($+2.2$\%) and $C_t$ ($-3.6$\%), demonstrating that the adopted ALM configuration and airfoil data provide sufficient accuracy for the present study.

\subsection*{Grid Independence Study}
\label{app:grid-independence}

To assess grid independence, three mesh resolutions are examined for Case~6. Table~\ref{tab:grid} summarizes the cell counts and the time-averaged power and thrust coefficients after the system reaches equilibrium. The average variation in these quantities is less than $3$\% across the different meshes, indicating that the turbine performance is sufficiently converged. To balance numerical accuracy and computational cost, the medium mesh is selected in the present study.

\begin{table}[!htbp]
\centering
\caption{Grid independence assessment based on time-averaged turbine performance.}\label{tab:grid}
\begin{tabular}{lrrrrr}
    \hline
    \multirow{2}{*}{Mesh}
    & \multicolumn{3}{c}{Cell count}
    & \multicolumn{2}{c}{Mean value} \\
    \cline{2-4}\cline{5-6}
    & Background & Overset & Total & $C_p$ [-] & $C_t$ [-] \\
    \hline
    Coarse & $2{,}100{,}380$ & $620{,}997$ & $2{,}721{,}377$ & 0.528 & 0.833 \\
    Medium & $2{,}552{,}556$ & $765{,}526$ & $3{,}318{,}082$ & 0.538 & 0.840 \\
    Fine   & $3{,}025{,}316$ & $947{,}618$ & $3{,}972{,}934$ & 0.517 & 0.823 \\
    \hline
\end{tabular}
\end{table}


\bibliographystyle{elsarticle-num-names}
\bibliography{references}






\end{document}